\documentclass[12pt]{article}
\usepackage{epsfig, graphics, subfigure}
\usepackage{amsfonts}
\usepackage{amsmath, amsthm}
\usepackage{eurosym}
\usepackage{mathtools, bm}
\usepackage{amssymb, bm}
\usepackage{enumerate}
\usepackage{xcolor}
\usepackage{tikz} 
\usepackage{array} 
\usepackage[utf8]{inputenc}

\def\bkR{{\rm I\kern-.17em R}}

\def \1n{1\hskip -3pt \mbox{N}}

\def \Frac {\displaystyle \frac }

\def \Sum {\displaystyle \sum }

\newtheorem{thm}{Theorem}
\newtheorem{prop}[thm]{Proposition}
\newcommand{\citedprophead}[3]{\thmname{#1}\thmnumber{ #2}\thmnote{ \textnormal{[#3]}}}
\newtheorem{lm}{Lemma}
\newtheorem{coro}{Corollary}
\newtheorem{rem}{Remark}
\newtheorem{defn}{Definition}

\theoremstyle{definition}
\newtheorem{exm}{Example}

\begin{document}

\title{\Large Decomposability of Bounded Count Distributions\\and Determinantal Point Processes}
\author{Christian Gouri\'eroux\thanks{University of Toronto, TSE, and CREST. Email: christian.gourieroux@ensae.fr}
  \enspace and Yang Lu\thanks{Concordia University, Montreal, Canada. Email: yang.lu@concordia.ca}}
\date{\today}
\begingroup
  \makeatletter
  \let\@fnsymbol\@arabic
  \makeatother
  \maketitle
\endgroup
\setcounter{footnote}{2}

\begin{center}
  \textbf{Abstract}
\end{center}
\noindent
What does the distribution of the number $Y$ of events among $n$ units, such as the number of defaults in a loan portfolio, reveal about the dependence among the units? {Independent units generate a Poisson-binomial count. We introduce the larger class of pair-decomposable counts, which can be generated by mutually independent groups of one or two units, and characterize it through the factorization of the probability generating function. We then model the dependence among the units by a determinantal point process (DPP) and investigate which DPPs lead to Poisson-binomial, pair-decomposable and non-pair-decomposable count distributions. We derive tests of the pair-decomposability and Poisson-binomial hypotheses and apply them to data breaches and motor insurance claims.}

\bigskip
\begingroup
\par
\endgroup

\vfill
\begingroup
\footnotesize
\noindent
\textbf{Acknowledgments:} Gouri\'eroux gratefully acknowledges financial support of the ACPR Chair
``Regulation and Systemic Risks'', and the ERC DYSMOIA.
Lu acknowledges support from NSERC (grant~no.~\mbox{RGPIN-2021-04144}) and
SSHRC (grant~no.~100010986).


\par
\endgroup
\newpage

\section{Introduction}
\setcounter{equation}{0}\def\theequation{1.\arabic{equation}}
{
{{Consider $n$ individual risks, or units, such as loans or cyber insurance policies, and the number $Y$ of losses among them. What does the distribution of $Y$ reveal about the dependence among the risks?}
{One way to describe the dependence among the $n$ risks is to partition them into mutually independent groups. Then $Y$ is the sum of the independent counts of these groups.} How many such groups can there be? To answer this question, we consider {a decomposition of the form:}}
\begin{equation}
\label{decomposition}
  Y \overset{d}{=}  \Sum^J_{j=1} {Y_j},
\end{equation}
\noindent where $\overset{d}{=}$ denotes equality in distribution {and the $Y_j$ are independent counts, none of which is identically zero. We require each $Y_j$ to have an \emph{indecomposable} distribution, meaning that $Y_j$ cannot be decomposed further into the sum of two such counts.} Equivalently, we factor the probability generating function (p.g.f.) of $Y$, a polynomial of degree $n$ when $P(Y=n)>0$, into indecomposable p.g.f.'s.
\looseness=-1 {If each component corresponds to a single risk, $Y$ is a sum of independent Bernoulli variables with possibly different loss probabilities, and its distribution is called \emph{Poisson-binomial} [Tang and Tang (2023)].} We obtain a larger class by also allowing components that correspond to a pair of risks, whose losses are independent conditional on a common stochastic loss probability, or intensity, $\pi$. We call sums of independent components of these two types \emph{pair-decomposable}. {The Poisson-binomial class is thus contained in the pair-decomposable class, which in turn is contained in the class of all discrete distributions on $\{0,\ldots,n\}$. We show that the decomposition \eqref{decomposition} of a pair-decomposable distribution into indecomposable components is unique up to permutation of the components.} Recovering the components from the distribution of their sum is a deconvolution problem. It is related to independent component analysis (ICA), which recovers independent sources from several observed linear combinations of them [Comon (1994), Gouri\'eroux, Monfort and Renne (2017)]. Here there is a single sum, so that identification requires restrictions on the distributions of the components, such as pair-decomposability.\vspace{1em}
{{We next ask what these three classes reveal about the dependence structure of the individual loss indicators. To this end, we model the indicators by a determinantal point process (DPP), a tractable family of models for multivariate binary variables characterized by a kernel matrix. Every count distribution with $p_0=P(Y=0)>0$ can be generated by a DPP [Kellogg (1972), Poinas (2026)]. The question is then which properties of the kernel can be inferred from the count distribution. We show that, when $p_n=P(Y=n)>0$, the risks can be partitioned into at most $J_{\max}$ mutually independent groups, where $J_{\max}$ is the largest number of components in a decomposition of the form \eqref{decomposition}, and that this bound is sharp. In particular, if the count is indecomposable, the risks necessarily form a single dependent group. The count also reveals whether the DPP must include interactions among more than two risks. Every kernel generating the count contains a cycle of length three or more if and only if the count is not pair-decomposable. Kernels whose symmetric part is positive semidefinite [Gartrell et al. (2019)] generate only pair-decomposable counts [Poinas (2026)], hence no indecomposable count when $n\geq3$. By contrast, the diagonally dominant kernels of Arai (2021) generate exactly the count distributions with full support,\footnote{A count distribution on $\{0,\ldots,n\}$ has full support if $p_k>0$ for every $k=0,\ldots,n$.} indecomposable or not.}}\vspace{1em}

{\emergencystretch=1em We also develop tests of the pair-decomposability and Poisson-binomial hypotheses. In a common-shock model for three loans, the test of pair-decomposability has power even when a pair-decomposable distribution has the same mean and variance as the count. Finally, we apply the tests to data breaches and motor insurance.\par}\vspace{1em}

{{Our results relate to several literatures.} The factorization of polynomials with nonnegative coefficients has been studied for the binding polynomials of biochemistry, where it is related to the cooperativity of the binding sites [Briggs (1985a,b), Kamizawa et al. (2024)], and for the distributions of aggregate counts [Klich (2026)]. For a DPP model with a symmetric kernel, the count is Poisson-binomial [Hough et al. (2006), Borcea, Br\"and\'en and Liggett (2009)]. A companion paper [Gouri\'eroux and Lu (2026)] studies the identification and estimation of nonsymmetric DPP kernels when the individual loss indicators are observed.}\vspace{1em}

The plan of the paper is as follows. Section \ref{sec:decomp} reviews the decomposability of count distributions {and} introduces the {pair-decomposable} distributions{.} {Section~\ref{sec:determinantal} characterizes the Poisson-binomial and pair-decomposable classes by determinantal inequalities. Section~\ref{sec:ldpp} relates the count distribution of a DPP to the number of independent groups of units and to the cycles of the kernel. It also compares the restrictions imposed on the count distribution by pairwise determinantal and pairwise log-linear interactions.} Section {\ref{sec:inference} develops statistical inference, with tests based on the determinantal inequalities for $n=3$ and $n=4$ and likelihood ratio tests for general $n$.} Section~\ref{sec:applications} presents the applications. Section {\ref{sec:conclusion}} concludes. Propositions with a reference in their heading are taken from the literature. Proofs are gathered in online appendices.

}


\section{Decomposability}
{\label{sec:decomp}}
\setcounter{equation}{0}\def\theequation{2.\arabic{equation}}

{This section relates the decomposability of a count variable to the factorization of its probability generating function and introduces the pair-decomposable class.}

\subsection{Decomposability and factorization of the p.g.f.}
{\label{sec:pgf}}

{Let $n$ be the finite maximum value of a count variable $Y$. Its probability mass function (p.m.f.) is $p_i=P(Y=i)$ for $i=0,\ldots,n$, with $p_n>0$. The probability generating function (p.g.f.) of $Y$ is:}

\begin{equation}
\label{pgfdef}
  P (z) = E (z^Y) = \Sum^n_{i=0} p_i z^i = p_n \Sum^n_{i=0} a_i z^i,
\end{equation}

\noindent where $z \in \mathbb{C}$ and $a_i = p_i/p_n$, $i=0,\ldots,n$.\vspace{1em}

The p.g.f. is a polynomial of degree $n$ with nonnegative coefficients satisfying $P(1)=1$.

{
\begin{defn}\label{def:decomposability}
The distribution of $Y$ is decomposable if $Y\overset{d}{=}U+V$ for independent count variables $U$ and $V$, each with positive probability of taking a nonzero value. A polynomial with nonnegative coefficients is decomposable if it is the product of two polynomials with nonnegative coefficients, each of degree at least one.
\end{defn}

{Independence gives $P(z)=E(z^U)E(z^V)$ when $Y\overset{d}{=}U+V$. Conversely, if $P=QR$ as in Definition~\ref{def:decomposability}, then $Q/Q(1)$ and $R/R(1)$ are p.g.f.'s whose product is $P$.}}

It is well known that a real polynomial can be written as a product of real polynomials of degree 1 corresponding to its real roots and of real polynomials of degree 2 corresponding to complex conjugate roots. {The real factors, however, may contain negative coefficients, and only those with nonnegative coefficients are proportional to p.g.f.'s.} Since $P(z)>0$ for $z>0$, the real roots of $P$ are nonpositive, and {even} negative if $p_0>0$.

\subsection{Indecomposable distributions for $n\leq 3$}

\subsubsection{Case  $n=1$}

The count variable $Y$ takes the values 0 and 1, and follows the Bernoulli distribution $\mathcal{B}(1,q)$ with $q=p_1$. Its p.g.f. $P(z)=1-q+qz$ is a polynomial of degree one. It cannot be the product of two polynomials of degree at least one, so that the distribution is indecomposable by Definition~\ref{def:decomposability}.\footnote{{The Bernoulli distribution is indecomposable even among real-valued random variables} [Lukacs (1972), Section 4].}\vspace{1em}

\subsubsection{Case  $n=2$}

Consider the quadratic polynomial $z^2+a_1z+a_0$ with $a_1,a_0\geq 0$. The sum of its roots is nonpositive and their product {is} nonnegative. If the roots are real, both are nonpositive, and the polynomial factors into two linear polynomials with nonnegative coefficients. If the roots form a conjugate pair, the polynomial is indecomposable. We deduce that this polynomial of degree 2 is indecomposable if and only if the following determinantal condition is satisfied:
\begin{equation}
	\label{discriminant}
\Delta \equiv a^2_1 - 4 a_0 < 0 \Longleftrightarrow p^2_1 - 4 p_0\; p_2 < 0 \Longleftrightarrow \det \left( \begin{array}{cc} p_0 & p_1/2 \\ p_1/2 & p_2 \end{array}\right) > 0.
\end{equation}

\noindent A stochastic intensity is a nondegenerate random probability $\pi$. We say that $Y$ has a $\mathcal{B}(n,\pi)$ distribution with stochastic intensity $\pi$ if, conditional on $\pi$, $Y$ is binomial with parameters $n$ and $\pi$.\vspace{1em}

\begingroup
\let\thmhead\citedprophead
\begin{prop}[see Leonetti (2018)]\label{prop:n2}
A distribution on $\{0,1,2\}$ with $p_2>0$ is indecomposable if and only if it is a $\mathcal{B}(2,\pi)$ distribution with stochastic intensity $\pi$.
\end{prop}
\endgroup


In Proposition~\ref{prop:n2}, the distribution of $Y$ depends on that of $\pi$ only through $E\pi=p_1/2+p_2$ and $E\pi^2=p_2$. The distribution of $\pi$ is therefore not unique if $p_1>0$. If $p_1=0$, $\pi$ is Bernoulli with $P(\pi=1)=p_2$. When $Y$ is decomposable, it is distributed as the sum of two independent Bernoulli variables, whose parameters $q_1$ and $q_2$ are determined up to permutation by:
$$
(1-q_1 +q_1 z)(1-q_2 +q_2 z)= p_0  + p_1 z+p_2 z^2.
$$

\begin{exm}
\label{exm:poisson2}
Let $X$ follow a Poisson distribution with intensity $\lambda>0$. The Poisson distribution is infinitely divisible{, and hence decomposable}. We investigate whether decomposability is preserved under two different ways of bounding the observed count $Y$ at $2$.
\begin{enumerate}[$i)$]
\item \emph{Truncation.} Observations for which $X>2$ are discarded. Thus, $Y$ has the conditional distribution of $X$ given $X\leq 2$. Since
\[
(p_0,p_1,p_2)\propto
\left(1,\lambda,\frac{\lambda^2}{2}\right),
\]
we have $p_1^2=2p_0p_2$.
\item \emph{Censoring.} Observations for which $X>2$ are recorded as $2$. Thus, $Y=\min(X,2)$. Since
\[
(p_0,p_1,p_2)\propto
\left(1,\lambda,e^\lambda-1-\lambda\right),
\]
and $e^\lambda-1-\lambda>\lambda^2/2$, we have $p_1^2<2p_0p_2$.
\end{enumerate}
In both cases, $p_1^2<4p_0p_2$. Therefore, by \eqref{discriminant}, both distributions are indecomposable for every $\lambda>0$.
\end{exm}

\subsubsection{Case $n=3$}

{
{For a count variable with maximum value $3$, the p.g.f. is the cubic polynomial} $P(z)=p_0+p_1z+p_2z^2+p_3z^3$, with $p_3>0${. Let} $D=p_1p_2-p_0p_3${, and let $\Delta_3$ be the discriminant of $P$, given by:}
\[
\Delta_3=18p_0p_1p_2p_3-4p_0p_2^3+p_1^2p_2^2-4p_3p_1^3-27p_0^2p_3^2.
\]

\noindent The following proposition classifies count distributions on $\{0,1,2,3\}$ according to the signs of $\Delta_3$ and $D$.

\begingroup
\let\thmhead\citedprophead
\begin{prop}[see Zhi and Liu (1999, Theorem~1)]\label{prop:n3}
Let $Y$ be a count variable on $\{0,1,2,3\}$ with $p_3>0$.
\begin{enumerate}[$i)$]
\item $Y$ is distributed as a sum of three independent Bernoulli variables if and only if $\Delta_3\geq 0$.
\item $Y$ is distributed as the sum of a Bernoulli variable and an independent $\mathcal{B}(2,\pi)$ variable with stochastic intensity if and only if $\Delta_3<0$ and $D\geq 0$.
\item $Y$ is indecomposable if and only if $D<0$.
\end{enumerate}
These three cases are mutually exclusive and cover all the distributions with $p_3>0$.
\end{prop}
\endgroup

For example, $P(z)=\tfrac12(1+z^3)$ is indecomposable since $D=-\tfrac14$. In its real factorization, $1+z^3=(1+z)(z^2-z+1)$, the quadratic {polynomial has a negative coefficient.}

\begin{exm}
\label{exm:poisson3}
We now raise the maximum value of $Y$ in Example~\ref{exm:poisson2} from $n=2$ to $n=3$.
\begin{enumerate}[$i)$]
\item \emph{Truncation.} For $Y$ distributed as $X$ conditional on $X\leq 3$, we have
\[
(p_0,p_1,p_2,p_3)\propto
\left(1,\lambda,\frac{\lambda^2}{2},\frac{\lambda^3}{6}\right).
\]
Thus $p_1p_2=3p_0p_3$, so that $D>0$. By Proposition~\ref{prop:n3}, the truncated Poisson distribution is decomposable for every $\lambda>0$.
\item \emph{Censoring.} For $Y=\min(X,3)$, we have
{\[
(p_0,p_1,p_2,p_3)\propto
\left(1,\lambda,\frac{\lambda^2}{2},e^\lambda-1-\lambda-\frac{\lambda^2}{2}\right),
\]
so that $D$ has the sign of $1+\lambda+\lambda^2/2+\lambda^3/2-e^\lambda$.}
The censored Poisson distribution is decomposable if and only if $\lambda\leq\lambda^*$, where $\lambda^*\simeq 3.384$ is the unique strictly positive solution of
\[
e^\lambda=1+\lambda+\frac{\lambda^2}{2}+\frac{\lambda^3}{2}.
\]
Indeed, the function $(e^\lambda-1-\lambda-\lambda^2/2)/\lambda^3$ increases strictly from $1/6$ to infinity, as follows from its power series.
\end{enumerate}
\end{exm}
}

\subsection{{Pair-decomposable distributions}}
{\label{sec:bsid}}

{
For $n\le 2$, the indecomposable distributions are the Bernoulli distributions and the $\mathcal{B}(2,\pi)$ distributions with stochastic intensity (Proposition \ref{prop:n2}). We use them as building blocks.

\begin{defn}
\label{def:bsid}
A count variable $Y$ on $\{0,\ldots,n\}$ is {pair-decomposable} if $Y\overset{d}{=}\sum_{j=1}^J {Y_j}$, where the variables {$Y_j$} are independent, each with either a Bernoulli distribution or a $\mathcal{B}(2,\pi_j)$ distribution with stochastic intensity $\pi_j$. Its distribution is then called {pair-decomposable}. If all the $Y_j$ are Bernoulli, $Y$ and its distribution are called Poisson-binomial.
\end{defn}

Each component of a {pair-decomposable} distribution can thus be represented by a single unit or by an exchangeable pair of units sharing a stochastic intensity.
}

\begingroup
\let\thmhead\citedprophead
\begin{prop}[see Lebowitz et al. (2016, Section~3.1)]\label{main}
A count variable $Y$ on $\{0,\ldots,n\}$ is {pair-decomposable} if and only if all the roots of $P(z)=\sum_{i=0}^n p_iz^i$ have nonpositive real parts.
\end{prop}
\endgroup

{For a pair-decomposable count, the unique factorization of the standardized p.g.f. into irreducible polynomials over the reals is:}
\begin{equation}
\label{factorization}
\tilde{P}(z)={\frac{P(z)}{p_n}=}\prod_{j=1}^{J_0} (z+ \gamma_j) \prod_{j=1}^{J_1} (z^2+ \gamma_{j1}z+ \gamma_{j0}),
\end{equation}
where $\gamma_j,\gamma_{j1},\gamma_{j0}\geq 0$ and $\gamma_{j1}^2-4\gamma_{j0}<0$. {Counting multiplicities, $P$ has $J_0$ real roots and $J_1$ complex conjugate pairs, so that $J_0+2J_1=n$.} The boundary case $\gamma_{j1}=0$ corresponds to a pair of purely imaginary roots. {Since each factor is proportional to a p.g.f., the factorization~\eqref{factorization} identifies $J_0$, $J_1$ and {the distributions of the indecomposable count components in \eqref{decomposition}} up to permutation [see Briggs (1985b, Section~3) for roots with negative real parts].} The orders $J_0$, $J_1$ and the coefficients $\gamma_j$, $\gamma_{j1}$, $\gamma_{j0}$ thus provide an alternative parametrization of the pair-decomposable distributions, which will be used for statistical inference.

{
{Outside the pair-decomposable class, {even the number of indecomposable components can vary from one decomposition to another, as the next example shows.}

\begin{exm}
\label{exm:two-decompositions}
{Consider the p.g.f. $P$ given by}
\[
18P(z)=(1+z^3)(2+z)^2=(1+z)(4+z^2+3z^3+z^4).
\]
After normalization at $z=1$, these factorizations give {decompositions into three and two indecomposable components}, respectively. Indeed, in any factorization of the cubic or quartic into polynomials with nonnegative coefficients, each factor has a positive constant term and a zero linear coefficient. This rules out linear factors. Two such quadratics would give an even polynomial, whereas the quartic has a nonzero cubic term.
\end{exm}}

The components can also differ when their number and sizes are known. For instance, $(z+2)(z^3+2z^2+2z+15)=(z+3)(z^3+z^2+3z+10)$ [Zhi and Liu (1999, equation~(1))], where both cubics are indecomposable by Proposition~\ref{prop:n3}. Contrary to ICA with as many observed variables as sources, the independence and non-Gaussianity of the components are therefore not sufficient for identification.

{Proposition \ref{prop:n2} does not extend to $n=3$, in either direction. First, a $\mathcal{B}(3,\pi)$ distribution with stochastic intensity $\pi$ can be decomposable. For example, if $\pi$ takes the values 0.4 and 0.6 with equal probability, then $P(z)=(1+z)(0.14+0.22z+0.14z^2)$. Second, an indecomposable distribution need not be a $\mathcal{B}(3,\pi)$ distribution with stochastic intensity. The latter satisfies $p_1^2\le 3p_0p_2$, by the {Cauchy-Schwarz} inequality applied to $p_1=3E[\pi(1-\pi)^2]$, $p_0=E[(1-\pi)^3]$ and $p_2=3E[\pi^2(1-\pi)]$. The distribution $p=(0.10,\allowbreak 0.30,\allowbreak 0.05,\allowbreak 0.55)$ is indecomposable by Proposition \ref{prop:n3}, since $D=0.015-0.055<0$, but $p_1^2=0.09>3p_0p_2=0.015$.}
}

{
\subsection{{Upper bound on dispersion}}
\label{sec:dispersion}

{The decompositions of Section \ref{sec:bsid} imply an upper bound on the variance of the count variable $Y$ in terms of the largest value an independent component can take.}
}

{
{
\begin{prop}
\label{thm:bsid-dispersion}
\label{coro:ceilings}
Let $Y=\sum_{j=1}^J {Y_j}$, where the variables {$Y_j$} are independent and take values in $\{0,\ldots,n_j\}$. Let $\mu=E(Y)$. If $n_j\le c$ for every $j$, $\sum_{j=1}^J n_j\le n$, and $n>0$, then
\[
\operatorname{Var}(Y)\le c\,\mu\left(1-\frac{\mu}{n}\right).
\]
\begin{samepage}
In particular:
\begin{enumerate}[$i)$]
\item If $Y$ is Poisson-binomial ($c=1$), then $\operatorname{Var}(Y)\le\mu(1-\mu/n)$.
\item If $Y$ is pair-decomposable ($c=2$), then $\operatorname{Var}(Y)\le2\mu(1-\mu/n)$.
\item For any distribution on $\{0,\ldots,n\}$ ($J=1$, $c=n$), $\operatorname{Var}(Y)\le\mu(n-\mu)$.
\end{enumerate}
\end{samepage}
{\color{black}These bounds are attained by the binomial distribution $\mathcal{B}(n,q)$, by the distribution of $2X$ with $X\sim\mathcal{B}(n/2,q)$ when $n$ is even, and by the distributions on $\{0,n\}$, respectively.}
\end{prop}
}

\begin{proof}
See Online Appendix \ref{oa:dispersion}.
\end{proof}

{For $n=3$ and $1/2\leq\mu\leq5/2$, Online Appendix~\ref{oa:sharp} gives the sharp variance bound $\bar V_3(\mu)=\mu+1/4-(\mu-1/2)^2/2$ for pair-decomposable counts.}

{A count distribution can satisfy the variance bound in~$ii)$ without being pair-decomposable. For instance, the indecomposable distribution $p=(0.10,\allowbreak 0.30,\allowbreak 0.05,\allowbreak 0.55)$ of Section~\ref{sec:bsid} has variance 1.25, below the bound $2\mu(1-\mu/3)=1.30$.}
}

\section{{Determinantal inequalities}}
{\label{sec:determinantal}}
\setcounter{equation}{0}\def\theequation{\thesection.\arabic{equation}}

{
{A distribution is Poisson-binomial if and only if all the roots of its p.g.f. $P$ are real, and pair-decomposable if and only if all the roots have nonpositive real parts (Proposition \ref{main}).} This section expresses these two conditions through minors of Hermite, Toeplitz and Hurwitz matrices constructed from the coefficients of $P$, which avoids computing the roots.
}

\subsection{{Real roots and Poisson-binomial distributions}}
\label{sec:realroots}

{
\noindent\textbf{Hermite matrix.} Let $r_1,\ldots,r_n$ denote the roots of $P$, counted with their multiplicities, and $s_k=\sum_{i=1}^n r_i^k$, $k\geq 0$, their power sums. The zeroth power sum is $s_0=n$. Newton's identities give the following recursions for the remaining power sums in terms of the probabilities:
$$
\begin{array}{ll}
p_ns_k+p_{n-1}s_{k-1}+\cdots+p_{n-k+1}s_1+kp_{n-k}=0, & 1\leq k\leq n,\\
p_ns_k+p_{n-1}s_{k-1}+\cdots+p_0s_{k-n}=0, & k>n.
\end{array}
$$
The Hermite matrix of $P$ is the $(n,n)$ matrix $M$ with elements $s_{i+j}$, $i,j=0,\ldots,n-1$.\footnote{Such a matrix, whose elements depend only on the sum of the row and column indices, is called a Hankel matrix.} Throughout, SPSD stands for symmetric positive semidefinite.

\begingroup
\let\thmhead\citedprophead
\begin{prop}[see Hermite (1856) and Gantmacher (1959, Ch.~XV, \S\,9, Theorem~6)]\label{prop:hermite}
Let $M$ denote the Hermite matrix of the polynomial $P$.
\begin{enumerate}[$i)$]
\item The rank of $M$ is the number of distinct roots of $P$, and its signature, that is, its number of positive eigenvalues minus its number of negative eigenvalues, is the number of distinct real roots of $P$.
\item $Y$ is Poisson-binomial if and only if $M$ is SPSD.
\end{enumerate}
\end{prop}
\endgroup

When the roots of $P$ are distinct, the condition of Proposition \ref{prop:hermite} $ii)$ reduces to the positivity of the leading principal minors of $M$ of order $k=2,\ldots,n$, the minor of order 1 being $s_0=n$. In general, we can check whether $M$ is SPSD by examining all its principal minors or its smallest eigenvalue.\vspace{1em}

\noindent\textbf{The discriminant for small $n$.} The last leading principal minor of $M$ gives the discriminant of $P$:
$$
\Delta_n=p_n^{2n-2}\det M=p_n^{2n-2}\prod_{i<j}(r_i-r_j)^2,
$$
which is a polynomial in the probabilities.\footnote{Equivalently, $\Delta_n=(-1)^{n(n-1)/2}\det S_n/p_n$, where $S_n$ is the Sylvester matrix of $P$ and of its derivative $P'$, of dimension $(2n-1,2n-1)$ [Gelfand et al. (2008), Janson (2010)].} If all the roots are real, $\Delta_n\geq 0$. For $n=2$, $\Delta_2=p_1^2-4p_0p_2$, and, for $n=3$, $\Delta_3$ is given before Proposition \ref{prop:n3}. For $n\leq 3$, the condition $\Delta_n\geq 0$ is also sufficient [see \eqref{discriminant} and Proposition \ref{prop:n3}], since $P$ has at most one pair of nonreal roots, which would make $\Delta_n$ negative.

For $n\geq 4$, the condition $\Delta_n\geq 0$ is no longer sufficient. Indeed, when the roots are distinct, $\Delta_n$ has the sign of $(-1)^m$, where $m$ is the number of pairs of nonreal roots [Gelfand et al. (2008), Janson (2010)]. For instance, when $n=4$ and the roots are distinct, $\Delta_4>0$ both when all the roots are real and when all the roots are nonreal. This explains why lower-order principal minors are needed to check whether $M$ is SPSD.\vspace{1em}

\noindent\textbf{Toeplitz matrix.} A second characterization of Poisson-binomial distributions uses an infinite matrix constructed directly from the probabilities.

\begingroup
\let\thmhead\citedprophead
\begin{prop}[see Aissen et al. (1952)]\label{prop:toeplitz}
Let $T=(p_{j-i})_{i,j\geq 1}$ denote the infinite Toeplitz matrix, where $p_k=0$ for $k<0$ or $k>n$. The distribution of $Y$ is Poisson-binomial if and only if every minor of $T$ is nonnegative.
\end{prop}
\endgroup

This characterization involves infinitely many minors.\footnote{{A finite section of $T$ does not give a sufficient condition, contrary to Tang and Tang (2023) [see Gouri\'eroux and Lu (2024)].}} {The minors of size 2 of $T$ give the log-concavity condition $p_i^2\geq p_{i-1}p_{i+1}$. This condition is weaker than the corresponding Newton inequality $p_i^2\geq(1+1/i)\,[1+1/(n-i)]\,p_{i-1}p_{i+1}$ [Hardy, Littlewood and P\'olya (1952)], which is itself only necessary. The minors of size 2 are therefore not sufficient, and minors of larger sizes are needed.}
}

\subsection{{Real parts of the roots and pair-decomposable distributions}}
{\label{sec:signs}}

{\noindent\textbf{Hurwitz matrix.} A polynomial all of whose roots have negative real parts is called a Hurwitz polynomial. This property can be characterized by the leading principal minors of its Hurwitz matrix. For the polynomial $P$, the Hurwitz matrix is the $(n,n)$ matrix $H$ with element $p_{n+i-2j}$ in row $i$ and column $j$, where $p_k=0$ if $k<0$ or $k>n$. The odd rows of $H$ contain $p_{n-1},p_{n-3},\ldots$, the even rows contain $p_n,p_{n-2},\ldots$, and each pair of rows is shifted one column to the right of the previous pair. For $n=4$, the matrix takes the following form:
\[
H=\begin{pmatrix}p_3&p_1&0&0\\ p_4&p_2&p_0&0\\ 0&p_3&p_1&0\\ 0&p_4&p_2&p_0\end{pmatrix}.
\]
Let $\delta_k(P)$, $k=1,\ldots,n$, denote the leading principal minors of $H$, that is, the determinants of its upper-left $(k,k)$ blocks. Since the last column of $H$ has the single nonzero element $p_0$, we have $\delta_n(P)=p_0\,\delta_{n-1}(P)$. For $n=3$, $\delta_2(P)=p_1p_2-p_0p_3$ is the quantity $D$ of Proposition~\ref{prop:n3}. For $n=4$, $\delta_3(P)=p_1p_2p_3-p_0p_3^2-p_1^2p_4$.}

\begingroup
\let\thmhead\citedprophead
\begin{prop}[see Hurwitz (1895) and Li\'enard and Chipart (1914)]\label{hurwitz}
The real parts of the roots of a polynomial $P(z)$ are all negative if and only if {the leading principal minors $\delta_1(P),\ldots,\delta_n(P)$ of the Hurwitz matrix are positive.} {If moreover all the coefficients of $P$ are positive, this is also equivalent to $\delta_k(P)>0$ for the indices $k\geq 2$ such that $n-k$ is odd, that is, for $k=n-1,n-3,\ldots$}
\end{prop}
\endgroup
{
The first equivalence is the Routh-Hurwitz criterion and the second is the Li\'enard-Chipart criterion [see Gantmacher (1959, Ch.~XV)].
For distributions with full support, the Li\'enard-Chipart criterion reduces the number of inequalities from $n$ to $\lfloor (n-1)/2\rfloor$. This gives $\delta_2(P)>0$ for $n=3$, $\delta_3(P)>0$ for $n=4$, and both $\delta_2(P)>0$ and $\delta_4(P)>0$ for $n=5$.

{Pair-decomposability allows roots with zero real part. The weak inequalities $\delta_k(P)\geq 0$, $k=1,\ldots,n$, are then necessary [Asner (1970, Theorem 1)]. For $n=3$, they reduce to $D\geq 0$, which is also sufficient by Proposition \ref{prop:n3}. The next example shows that for $n=5$ they can fail to be sufficient, even under full support.}
}

{
\begin{exm}
\label{exm:degree5}
Consider the distributions with p.g.f.'s:
$$
\frac{(1+z)(z^4+2z^2+2)}{10}\qquad\mbox{and}\qquad\frac{(1+z)(1+z^2)^2}{8}.
$$
Their probabilities $(p_0,\ldots,p_5)$ are $(2,2,2,2,1,1)/10$ and $(1,1,2,2,1,1)/8$, respectively. {For both p.g.f.'s, $\delta_1(P)>0$ and $\delta_2(P)=\cdots=\delta_5(P)=0$. The first p.g.f. has two roots with positive real parts, since its quartic factor vanishes at $z^2=-1\pm i$. The second p.g.f. has roots $-1$ and $\pm i$, each imaginary root having multiplicity two. Thus the leading principal minors have the same signs in both cases, yet only the second distribution is pair-decomposable.}
\end{exm}

{In Example \ref{exm:degree5}, both p.g.f.'s are of the form $(1+z)Q(z^2)$, but only for the second distribution are all the roots of $Q$ real. This suggests isolating the largest even factor of $P$ before applying the Routh-Hurwitz criterion.

More generally, assume $p_0>0$.\footnote{{If $p_0=0$, let $m=\min\{k:p_k>0\}$. Since $P(z)$ is $z^m$ times the p.g.f. of $Y-m$, $Y$ and $Y-m$ belong to the same class of Section~\ref{sec:decomp}.}} Separating the even and odd powers of $z$, we obtain
$$
P(z)=P_e(z^2)+zP_o(z^2).
$$
For $\omega>0$, $\pm i\omega$ are roots of $P$ if and only if $-\omega^2$ is a common root of $P_e$ and $P_o$. Let $\Gamma$ be the greatest common divisor of $P_e$ and $P_o$, with leading coefficient one, and define the quotient:
$$
P_s(z)=P(z)/\Gamma(z^2).
$$

\begin{samepage}
\begingroup
\let\thmhead\citedprophead
\begin{prop}[see Adm et al. (2018, Section~4.2, p.~156)]\label{prop:bsid-gcd}
A count variable $Y$ on $\{0,\ldots,n\}$, with $p_0>0$ and $p_n>0$, is pair-decomposable if and only if the following two conditions hold.\footnote{Condition $i)$ holds automatically if $\Gamma$ is constant, and condition $ii)$ if $P_s$ is constant.}
\begin{enumerate}[$i)$]
\item All the roots of the greatest common divisor $\Gamma$ of $P_e$ and $P_o$ are real.
\item The leading principal minors of the Hurwitz matrix of $P_s$ are positive.
\end{enumerate}
\end{prop}
\endgroup
\end{samepage}

By Proposition \ref{prop:hermite} $i)$, condition $i)$ holds if and only if the Hermite matrix of $\Gamma$ is SPSD.

For small $n$, Proposition \ref{prop:bsid-gcd} yields the following characterizations.}

\begin{coro}
\label{coro:bsid-low-degree}
{Let $Y$ be a count variable on $\{0,\ldots,n\}$ with $p_0p_n>0$. For $n\in\{3,4,5\}$, $Y$ is pair-decomposable if and only if the following determinantal conditions hold:
\[
\begin{cases}
n=3 & \delta_2(P)=D\geq 0,\\[5pt]
n=4 & \begin{aligned}[t]
&p_1+p_3>0 \ \text{and}\ \delta_3(P)\geq 0,\\
&\text{or } p_1=p_3=0 \ \text{and}\ p_2^2\geq 4p_0p_4,
\end{aligned}\\[17pt]
n=5 & \begin{aligned}[t]
&\delta_2(P)>0 \ \text{and}\ \delta_4(P)\geq 0,\\
&\text{or } \delta_2(P)=\delta_4(P)=0 \ \text{and}\ p_2^2\geq 4p_0p_4.
\end{aligned}
\end{cases}
\]}
\end{coro}

\begin{proof}
See Online Appendix \ref{oa:low-degree}.
\end{proof}

{For $n=4$, under full support, the criterion reduces to $\delta_3(P)\geq 0$.}
}

{Table \ref{tab:classes} summarizes the three classes of Section \ref{sec:decomp}.}

\begin{table}[ht]
\centering
\small
\renewcommand{\arraystretch}{1.25}
\begin{tabular*}{\linewidth}{@{\extracolsep{\fill}}lccc@{}}
\hline
Class & Roots of $P$ & Criterion on $p$ & Bound on $\operatorname{Var}(Y)/E(Y)$ \\
\hline
Poisson-binomial & Real & Proposition~\ref{prop:hermite} & $1-\mu/n$\\
Pair-decomposable & $\mathrm{Re}\leq 0$ & Proposition~\ref{prop:bsid-gcd} & $2(1-\mu/n)$\\
General & Unrestricted & --- & $n-\mu$\\
\hline
\end{tabular*}
\caption{Three nested classes of count distributions on $\{0,\ldots,n\}$, with $\mu=E(Y)$. {The bound for pair-decomposable counts is attained for even $n$ (Section \ref{sec:dispersion}).}}
\label{tab:classes}
\end{table}

\section{Count distributions of DPPs}
{\label{sec:ldpp}}
\setcounter{equation}{0}\def\theequation{\thesection.\arabic{equation}}

{In this section we interpret the three classes of Section \ref{sec:decomp} in terms of dependence among the binary variables $X^*_1,\ldots,X^*_n$, where $X^*_i=1$ if unit $i$ has an event. We assume that their joint distribution belongs to the determinantal point process (DPP) family, with a possibly nonsymmetric kernel. The distribution of their sum $Y=X^*_1+\cdots+X^*_n$, taking values in $\{0,\ldots,n\}$, is called the count distribution of the DPP (CDPP).
{We consider two identification questions. What does the count distribution reveal about the joint distribution of the binary variables, and what does it reveal about the kernel?}}

\subsection{The DPP family for multivariate binary variables}
{For a subset $s$ of $\{1,\ldots,n\}$ with $n(s)$ elements and an $(n,n)$ matrix $A$, let $A_s$ denote the $\big(n(s),n(s)\big)$ submatrix of $A$ with rows and columns in $s$. Its determinant $\det A_s$ is a principal minor of $A$, with the convention $\det A_{\emptyset}=1$. By Kulesza and Taskar (2012, Theorem 2.1), we have:
\begin{equation}
\label{allprincipalminors}
\det(Id+A)=\sum_{s} \det A_s,
\end{equation}
where the sum is over the subsets $s$ of $\{1,\ldots,n\}$.}
{
\begin{defn}
\label{def:dpp}
Let $A$ be an $(n,n)$ $P_0$-matrix, that is, a matrix whose principal minors are nonnegative [Johnson, Smith and Tsatsomeros (2020)]. A determinantal point process (DPP) with kernel $A$ is a random set $S\subseteq\{1,\ldots,n\}$, or equivalently a vector of binary variables $(X_1^*,\ldots,X_n^*)$, where $S=\{i:X^*_i=1\}$. The probability mass function of $S$ is
\begin{equation}
\label{ldpp}
p(s)=P(S=s)=\frac{\det A_s}{\det(Id+A)}.
\end{equation}
The associated count is the cardinality $Y=n(S)$ of $S$.
\end{defn}
By {\eqref{allprincipalminors}}, these probabilities {sum up to one}. Moreover, $\det A_s=P(S=s)/P(S=\emptyset)$ is the odds of the configuration $s$ against the empty set. In particular, $a_{ii}$ is the odds of unit $i$ alone, and the odds of the pair $\{i,j\}$, $a_{ii}a_{jj}-a_{ij}a_{ji}$, are smaller (resp. larger) than under independence when $a_{ij}a_{ji}>0$ (resp. $<0$). The kernel $A$ is denoted by $L$ in Kulesza and Taskar (2012).
}

{The distribution of $S$ can also be characterized by its marginal kernel $K^+=A(Id+A)^{-1}$ [see Rising (2013)].
The inclusion probabilities are:
\begin{equation}
	\label{survival}
	P(s\subseteq S)=\det K^{+}_s.
\end{equation}
In particular, $P(X^*_i=1)=K^+_{ii}$ and $\operatorname{Cov}(X^*_i,X^*_j)=-K^+_{ij}K^+_{ji}$, $i\neq j$. {For a symmetric kernel $A$, the marginal kernel $K^+$ is also symmetric. These covariances are then nonpositive, and positive dependence requires a nonsymmetric kernel.}}

{
\begin{exm}
\label{exm:bivariate}
Let $n=2$ and $p_{x_1x_2}=P(X^*_1=x_1,X^*_2=x_2)$, with $p_{00}>0$. Consider the kernel:
\[
A=\begin{pmatrix} p_{10}/p_{00} & -1\\ (p_{00}p_{11}-p_{10}p_{01})/p_{00}^2 & p_{01}/p_{00}\end{pmatrix}.
\]
It satisfies $\det A=p_{11}/p_{00}$ and $\det(Id+A)=1/p_{00}$. By \eqref{ldpp}, every joint distribution of $(X^*_1,X^*_2)$ with $p_{00}>0$ is therefore a DPP. For every kernel generating this distribution, \eqref{ldpp} gives $a_{12}a_{21}=a_{11}a_{22}-\det A=-\operatorname{Cov}(X^*_1,X^*_2)/p_{00}^2$. Symmetric kernels thus generate exactly the DPP distributions with nonpositive covariance.
\end{exm}}

{The next proposition relates the kernel $A$ to the distribution of the count $Y$.}

\begin{prop}
	\label{eigenvalueroot}
	Let $A$ be a $P_0$-matrix and $S$ a random set with distribution~\eqref{ldpp}.
	\begin{enumerate}[$i)$]
\item The p.m.f. of $Y=n(S)$ is:
		\begin{equation}
			\label{pi}
		{p_k=P(Y=k)= \sum_{s: n(s)=k}} \frac{\det A_s}{\det (Id+A)}, \qquad {k=0,\ldots,n}.
		\end{equation}
		\item The p.g.f. of $Y=n(S)$ is:
		\begin{equation}
			\label{pgf}
		P(z){= \sum_{k=0}^n p_k z^k}= \frac{\det(Id+zA)}{\det(Id+A)}.
\end{equation}
		In particular, {$\lambda\neq 0$ is an eigenvalue of $A$ if and only if $-1/\lambda$ is a root of $P$}.
	\end{enumerate}
\end{prop}
\begin{proof}
See Online Appendix~\ref{oa:dpp-count}.
\end{proof}

\subsection{Partial identification of the DPP}
\label{sec:kernels}

We first recall which count distributions are generated by DPPs.

\subsubsection{The comonotonic DPP}

{

\begingroup
\let\thmhead\citedprophead
\begin{prop}[see Kellogg (1972, Theorem~4) and Poinas (2026, Proposition~2.9)]\label{prop:universal}
A distribution on $\{0,\ldots,n\}$ is a CDPP if and only if $p_0>0$. {Moreover, one kernel generating such a distribution is:
\begin{equation}
\label{poinaskernel}
A=\begin{pmatrix}
0 & -1 & & \\
 & \ddots & \ddots & \\
 & & 0 & -1\\
p_n/p_0 & \cdots & p_2/p_0 & p_1/p_0
\end{pmatrix},
\end{equation}
where the blank elements are zero.} {For this kernel, $P(S=s)=p_{n(s)}$ if $s=\emptyset$ or $s=\{k,\ldots,n\}$ for some $k$, and $P(S=s)=0$ otherwise.}
\end{prop}
\endgroup

{{Thus, the units with an event are always the last $Y$ units, that is,}
\[
X_i^*=\mathbf{1}\{Y\geq n-i+1\},\qquad i=1,\ldots,n.
\]

The binary variables are comonotonic, since they are nondecreasing functions of the same count. Moreover, for $i<j$, $X_i^*\leq X_j^*$, so that
\[
\operatorname{Cov}(X_i^*,X_j^*)
=P(X_i^*=1)P(X_j^*=0)
\geq p_np_0.
\]
Hence, if $p_0p_n>0$, the binary variables are pairwise positively correlated.}

{For $n=2$, the kernel \eqref{poinaskernel} is
\[
A=\begin{pmatrix}0&-1\\ p_2/p_0&p_1/p_0\end{pmatrix}.
\]
Since $\det(Id+A)=1/p_0$, \eqref{ldpp} gives $P(S=\emptyset)=p_0$, $P(S=\{1\})=0$, $P(S=\{2\})=p_1$ and $P(S=\{1,2\})=p_2$. When exactly one unit has an event, it is unit 2. Thus, $X_1^*=\mathbf{1}\{Y=2\}$ and $X_2^*=\mathbf{1}\{Y\geq1\}$. This DPP is the one of Example~\ref{exm:bivariate} with $p_{10}=0$.}

\begin{rem}
\label{rem:pzero}
If $p_0=0$, let $m=\min\{{k:p_k}>0\}$. By Proposition~\ref{prop:universal}, $Y-m$ is the count of a DPP on $n-m$ units, that is, $Y$ is generated by $m$ units for which $X_i^*=1$ almost surely and a DPP on the other units.
\end{rem}

}

\subsubsection{Decomposability and the number of groups}
\label{sec:independent-groups}

{Several DPPs can generate the same count distribution. For two units, the next example shows when the count distribution identifies the sign of the dependence between $X^*_1$ and $X^*_2$.

\begin{exm}
\label{exm:n2}
Let $n=2$, $p_0p_2>0$ and $p_{10}=P(X^*_1=1,X^*_2=0)$. Then $p_{00}=p_0$, $p_{11}=p_2$, $p_{01}=P(X^*_1=0,X^*_2=1)=p_1-p_{10}$, and the covariance~is:
\[
\begin{aligned}
\operatorname{Cov}(X^*_1,X^*_2)
&=p_{11}-(p_{10}+p_{11})(p_{01}+p_{11})\\
&=p_{00}p_{11}-p_{10}p_{01}\\
&=p_0p_2-p_{10}(p_1-p_{10}).
\end{aligned}
\]
By Example~\ref{exm:bivariate}, every $p_{10}\in[0,p_1]$ gives a DPP. Therefore, the covariance ranges over $[p_0p_2-p_1^2/4,\,p_0p_2]$. {The upper bound of this interval is attained for $p_{10}=0$ or $p_{10}=p_1$. The first case corresponds to the comonotonic DPP generated by the kernel of Proposition~\ref{prop:universal}, and the second is obtained by interchanging the two units.} Thus, the count identifies the sign of the dependence if and only if $p_1^2<4p_0p_2$, which is the condition for indecomposability in \eqref{discriminant}. The correlation is then positive. Otherwise, independence and positive correlation between $X^*_1$ and $X^*_2$ are possible. Negative correlation is also possible unless $Y$ is binomial. For instance, if $Y\sim\mathcal{B}(2,1/2)$, the two units are independent for $p_{10}=1/4$ and comonotonic for $p_{10}=0$.
\end{exm}}

{
Let us from now on focus on general $n$. For $p_0p_n>0$, what does the count distribution reveal about the number of independent groups of units?

For a subset $G$ of $\{1,\ldots,n\}$, let $X_G^*=(X_i^*)_{i\in G}$. For a given joint distribution $\mathcal{L}(X^*)$ of $X^*=(X_1^*,\ldots,X_n^*)$, define
\[
g(\mathcal{L}(X^*))=\max\left\{k:
\begin{array}{@{}l@{}}
\{G_1,\ldots,G_k\}\text{ is a partition of }\{1,\ldots,n\},\\
X_{G_1}^*,\ldots,X_{G_k}^*\text{ are mutually independent}
\end{array}
\right\}.
\]
Thus, $g(\mathcal{L}(X^*))=n$ if all the binary variables are independent, whereas $g(\mathcal{L}(X^*))=1$ if the units cannot be partitioned into two independent groups. In particular, the comonotonic DPP of Proposition~\ref{prop:universal} satisfies $g(\mathcal{L}(X^*))=1$.

Each partition of the units into mutually independent groups decomposes $Y$ into the independent counts of the groups. We therefore compare $g(\mathcal{L}(X^*))$ with the largest number $J_{\max}$ of components in a decomposition \eqref{decomposition} of $Y$, which depends only on the count distribution. For instance, in Example~\ref{exm:two-decompositions}, $J_{\max}=3$.

\begin{prop}
\label{prop:groups}
Fix a CDPP on $\{0,\ldots,n\}$ with $p_0p_n>0$. For every integer ${k=1,\ldots,J_{\max}}$, there exists a DPP generating this CDPP such that ${g(\mathcal{L}(X^*))=k}$. Conversely, no such DPP can have more than $J_{\max}$ mutually independent groups.
\end{prop}

\begin{proof}
See Online Appendix~\ref{oa:groups}.
\end{proof}

Thus, the count distribution identifies $g(\mathcal{L}(X^*))$ if and only if it is indecomposable, in which case the units necessarily form a single dependent group.

Let us now consider the Poisson-binomial and pair-decomposable distributions introduced in Section~\ref{sec:decomp}. For each of these two classes, we give a DPP representation attaining the upper bound $J_{\max}$ in Proposition~\ref{prop:groups}. Let $A$ be a kernel generating the given count distribution. By Proposition~\ref{eigenvalueroot}, the root criteria of Sections~\ref{sec:decomp} and~\ref{sec:determinantal} become conditions on the eigenvalues of $A$ [see Poinas (2026, Propositions 2.7 and 2.8)].

\begin{itemize}
\item \textbf{Poisson-binomial distributions.} The count $Y$ is Poisson-binomial if and only if all the eigenvalues of $A$ are real. This holds, in particular, for SPSD kernels [Hough et al. (2006), Kulesza and Taskar (2012)]. The diagonal kernel formed from the eigenvalues of $A$ generates the same count distribution by \eqref{pgf}. For this diagonal kernel, the $n$ units are independent, so that
\[
g(\mathcal{L}(X^*))=J_{\max}=n.
\]

\item \textbf{Pair-decomposable distributions.} The count is pair-decomposable if and only if all the eigenvalues of $A$ have nonnegative real parts. This holds, in particular, for kernels of the form
\begin{equation}
\label{nonsydpp}
A=\Sigma+\Omega,
\end{equation}
where $\Sigma$ is SPSD and $\Omega$ is skew-symmetric [Gartrell et al. (2019), Gouri\'eroux and Lu (2026, {Sections 2.2 and 3.4})]. {For a pair-decompos\-able count distribution, consider the block-diagonal kernel with a block $(\lambda)$ for each real eigenvalue $\lambda$ of $A$ and a block
\[
\begin{pmatrix} a & b\\ -b & a\end{pmatrix}
\]
for each pair of nonreal eigenvalues $a\pm ib$, $b>0$. It has the same eigenvalues as $A$, hence the same count distribution by \eqref{pgf}. It is of the form \eqref{nonsydpp} with a diagonal $\Sigma$. By the uniqueness of the decomposition into indecomposable components (Section~\ref{sec:bsid}), $J_{\max}=J_0+J_1$. For this block-diagonal kernel, the $J_0$ single units and $J_1$ exchangeable pairs form mutually independent groups, so that}
\[
g(\mathcal{L}(X^*))=J_{\max}=J_0+J_1.
\]
\end{itemize}
}

\subsection{Pairwise and higher-order interactions}
\label{sec:cycles}

{{In the block-diagonal kernel constructed for a pair-decomposable count in Section~\ref{sec:independent-groups},} each unit interacts with at most one other unit. Outside the pair-decomposable class, every partition into {mutually} independent groups has a group of at least three units. {Can interactions between two units at a time, such as between units 1 and 2 and between units 2 and 3, link three units into one such group? If so, are these pairwise interactions enough to generate a count that is not pair-decomposable?}}

\subsubsection{{Interaction graph and cycles}}
\label{sec:graph}

{{We first recall some graph terminology.} The interaction graph $\mathcal{G}(A)$ has vertices {$i=1,\ldots,n$} and an arc $i\to j$ if $i\neq j$ and $a_{ij}\neq0$. A cycle $\mathcal{C}=(i_1,\ldots,i_m)$ follows the arcs $i_1\to\cdots\to i_m\to i_1$ through $m\geq2$ distinct units, up to a circular shift. Its weight is $a(\mathcal{C})=a_{i_1i_2}\cdots a_{i_mi_1}$. We also write $\mathcal{C}$ for its set of units. Each permutation in the expansion of $\det A$ splits uniquely into disjoint cycles. A fixed point contributes $a_{ii}$ and a cycle of length $m\geq2$ contributes $(-1)^{m-1}a(\mathcal{C})$. We obtain:
\begin{equation}
\label{cycleexpansion}
\det A=\sum_{\{\mathcal{C}_1,\ldots,\mathcal{C}_k\}}\;\prod_{i\notin\mathcal{C}_1\cup\cdots\cup\mathcal{C}_k} a_{ii}\;\prod_{l=1}^{k}\left[(-1)^{m_l-1}a(\mathcal{C}_l)\right],
\end{equation}
where the sum is over the sets of pairwise disjoint cycles of $\mathcal{G}(A)$, including the empty set, and $m_l$ is the length of $\mathcal{C}_l$. {By \eqref{ldpp}, the {distribution} of the DPP depends on $A$ only through its diagonal elements and the weights of the cycles of $\mathcal{G}(A)$. This is why cycles play a central role in the identification and estimation of DPP kernels [Urschel et al. (2017), Brunel (2018)].}

For {instance, when}~$n=3$, this gives:
\[
\begin{aligned}
\det A_{\{1,2\}} &= a_{11}a_{22}-c_{12}, \\
\det A &= a_{11}a_{22}a_{33}-a_{33}c_{12}-a_{22}c_{13}-a_{11}c_{23}+\tau,
\end{aligned}
\]
where $c_{ij}=a_{ij}a_{ji}$ is the weight of the two-cycle $(i,j)$ and $\tau=a_{12}a_{23}a_{31}+a_{13}a_{32}a_{21}$ is the total weight of the two three-cycles. By \eqref{ldpp}, these determinants give the odds of $S=\{1,2\}$ and $S=\{1,2,3\}$, respectively, relative to $S=\emptyset$.

\begin{defn}
\label{def:interaction}
A cycle $\mathcal{C}$ of length $m$ of the interaction graph $\mathcal{G}(A)$ is called a determinantal interaction of order $m$ between the units of $\mathcal{C}$, with weight $a(\mathcal{C})$.
\end{defn}

{Two pairs sharing a unit can form one dependent group. Consider a kernel whose only cycles are $(1,2)$ and $(2,3)$, forming the chain:
$$
1\longleftrightarrow 2\longleftrightarrow 3.
$$
Any split into independent groups would separate a pair $\{i,j\}$ in the chain. By \eqref{ldpp}, this would imply $\det A_{\{i,j\}}=a_{ii}a_{jj}$, contradicting $c_{ij}\neq0$. The three units therefore form one group without a three-cycle.}}

\subsubsection{Pairwise interactions and pair-decomposability}
\label{sec:comparison}

{For each $m\geq2$ such that $p_m>0$, the arc $n\to n-m+1$ of kernel \eqref{poinaskernel} closes the cycle $\mathcal{C}_m=(n-m+1,\ldots,n)$. Thus, for $n\geq3$, even a Poisson-binomial count with $p_0p_n>0$ can be generated both by a kernel with a cycle of length $n$ and by a diagonal kernel without cycles. A long cycle in one kernel generating the count is therefore uninformative.

We now characterize the count distributions for which every kernel contains a cycle of length three or more.}

\begin{prop}
\label{thm:tree}
\leavevmode
\begin{enumerate}[$i)$]
\item For a count distribution on $\{0,\ldots,n\}$ with $p_0>0$, the following conditions are equivalent.
\begin{enumerate}[(a)]
\item It is pair-decomposable.
\item It can be generated by a block-diagonal kernel with blocks of size one or two.
\item It can be generated by a kernel whose interaction graph has no cycle of length three or more.
\end{enumerate}
\item For any kernel $A$ whose interaction graph has no cycle of length three or more, there exists a kernel $B=\Sigma+\Omega$, where $\Sigma$ is SPSD and $\Omega$ is skew-symmetric, generating the same DPP as $A$.
\end{enumerate}
\end{prop}

\begin{proof}
See Online Appendix~\ref{oa:tree}.
\end{proof}

{Part $i)$ concerns kernels that generate the same count distribution, and part $ii)$ kernels that generate the same DPP. In part $ii)$, $\Sigma$ cannot in general be chosen diagonal. For instance, by \eqref{ldpp}, any kernel generating the same DPP as $A=\left(\begin{smallmatrix}2&1\\1&2\end{smallmatrix}\right)$ has diagonal elements 2 and determinant 3, whereas $\Sigma=2Id$ and a skew-symmetric $\Omega$ give $\det(\Sigma+\Omega)=4+\omega_{12}^2\geq 4$.}


{
\begin{exm}
\label{exm:three-loans}
Consider three loans with kernel
\[
A=\begin{pmatrix}
1&2&0\\
-\tfrac12&1&2\\
0&-\tfrac12&1
\end{pmatrix}.
\]
The only cycles are $(1,2)$ and $(2,3)$. Thus $Y$ is pair-decomposable by Proposition~\ref{thm:tree}~{$i)$}. Indeed, \eqref{pgf} gives
\[
P(z)=\frac{1+3z+5z^2+3z^3}{12}
=\frac{1+z}{2}\,\frac{1+2z+3z^2}{6}.
\]

The symmetric part of $A$ has determinant $-1/8$ and hence is not SPSD. To construct the kernel $B$ of Proposition~\ref{thm:tree}~{$ii)$}, take $D=\operatorname{diag}(1,2,4)$. Then
\[
B=DAD^{-1}
=\begin{pmatrix}
1&1&0\\
-1&1&1\\
0&-1&1
\end{pmatrix}
=Id+\begin{pmatrix}
0&1&0\\
-1&0&1\\
0&-1&0
\end{pmatrix}.
\]
Thus $B=\Sigma+\Omega$ with $\Sigma=Id$ positive definite and $\Omega$ skew-symmetric. Since diagonal similarity preserves all principal minors, $A$ and $B$ generate the same DPP by \eqref{ldpp}.
\end{exm}

\begin{exm}
\label{exm:which-loans}
Consider the kernel $B$ of Example~\ref{exm:three-loans}. Let $s=\{i:x_i=1\}$ be the set of loans in default. The empty set and each singleton have principal minor one. For each adjacent pair the minor is $1\cdot 1-1\cdot(-1)=2$, whereas $\det B_{\{1,3\}}=1$. Finally, $\det B=3$.

Thus $\det B_s$ equals one plus the number of adjacent pairs in $s$, that is, $\det B_s=1+x_1x_2+x_2x_3$. Summing the eight minors gives $\det(Id+B)=1+3+(2+1+2)+3=12$. By \eqref{ldpp},
\[
P(X^*=x)=\frac{1+x_1x_2+x_2x_3}{12}
=\frac{2}{3}\cdot\frac{1}{8}
+\frac{1}{6}\cdot\frac{x_1x_2}{2}
+\frac{1}{6}\cdot\frac{x_2x_3}{2}.
\]
The last expression has the following interpretation.
\begin{itemize}
\item With probability $2/3$, the three loans default independently, each with probability $1/2$.
\item With probability $1/6$, a common shock causes loans 1 and 2 to default{, and loan 3 defaults independently} with probability $1/2$.
\item With probability $1/6$, a common shock causes loans 2 and 3 to default{, and loan 1 defaults independently} with probability $1/2$.
\end{itemize}
\end{exm}
}

{For $n=3$ units, the count with $P(z)=(1+z^3)/2$ is indecomposable by Proposition~\ref{prop:n3}, hence not pair-decomposable. In this case, $X_1^*=X_2^*=X_3^*=Y/3$. By \eqref{pi}, every kernel generating this count has zero singleton and pair minors and determinant one. Hence it has no two-cycle, although the binary variables are perfectly correlated. Its only cycle is a three-cycle of weight one, which identifies the kernel up to transposition and diagonal similarity [see also Hartfiel and Loewy (1984, Theorem~3)].}

{Figure \ref{fig:classes} compares the three classes for counts with $p_0>0$.}

{
\begin{figure}[ht]
\centering
\begin{tikzpicture}[x=1cm,y=1cm,font=\footnotesize,
  every node/.style={align=center},
  class/.style={fill=white,font=\small\bfseries,inner xsep=6pt,inner ysep=1pt}]
  \draw (0,0) rectangle (12,5.30);
  \node[class] at (6,5.30) {CDPP};
  \node at (6,4.40) {Outside the pair-decomposable class,\\
     every kernel contains a directed cycle of length at least three.};
  \draw (0.65,0.45) rectangle (11.35,3.48);
  \node[class] at (6,3.48) {Pair-decomposable};
  \node at (6,2.75) {A block-diagonal kernel with blocks of size at most two suffices.};
  \draw (1.30,0.90) rectangle (10.70,2.10);
  \node[class] at (6,2.10) {Poisson-binomial};
  \node at (6,1.42) {A diagonal kernel suffices.};
\end{tikzpicture}
\caption[Nested classes of count distributions with $p_0>0$ and their DPP representations.]%
  {\centering Nested classes of count distributions with $p_0>0$ \mbox{and their DPP representations.}}
\label{fig:classes}
\end{figure}
}
\subsubsection{{Log-linear and DPP interactions}}
\label{sec:higher}

{
{Let us compare the determinantal interactions of Definition~\ref{def:interaction} with log-linear interactions for a vector of binary variables. With at most pairwise interactions, the log-linear probability model of Gouri\'eroux and Meddahi (2025) takes the form}
\begin{equation}
\label{loglinear}
\log P(X^*=x)=\mu+\sum_{i=1}^n\alpha_ix_i+\sum_{i<j}\beta_{ij}x_ix_j,\qquad x\in\{0,1\}^n.
\end{equation}
{The constant $\mu$ normalizes the probabilities. In this model, the conditional log odds ratio of units $i$ and $j$ equals $\beta_{ij}$ for every configuration of the remaining units.

For a DPP assigning positive probability to every configuration, \eqref{ldpp} gives
\[
\log P(X^*=x)=-\log\det(Id+A)+\log\det A_s,\qquad s=\{i:x_i=1\}.
\]

If this DPP satisfies \eqref{loglinear}, evaluating the two expressions at the empty set, singletons and pairs gives
\begin{equation}
\label{loglinearcoef}
\mu=-\log\det(Id+A),\qquad
\alpha_i=\log a_{ii},\qquad
\beta_{ij}=\log\left(1-\frac{a_{ij}a_{ji}}{a_{ii}a_{jj}}\right).
\end{equation}
Under \eqref{loglinear}, $\beta_{ij}\ne0$ if and only if both arcs $i\to j$ and $j\to i$ are present, forming a two-cycle. Thus the absence of two-cycles in this model is equivalent to $\beta_{ij}=0$ for all $i<j$. In that case the binary variables are mutually independent and the count is Poisson-binomial.


\begin{exm}
\label{exm:loglinear-chain}
Consider again the DPP of Example~\ref{exm:three-loans}. Its kernel has only pairwise determinantal interactions. Does its joint distribution satisfy \eqref{loglinear}?

If so, \eqref{loglinearcoef} implies
\[
\alpha_1=\alpha_2=\alpha_3=0,\qquad
\beta_{12}=\beta_{23}=\log 2,\qquad
\beta_{13}=0.
\]
Under \eqref{loglinear}, we would then have
\[
\frac{P(X^*=(1,1,1))}{P(X^*=(0,0,0))}
=\exp(\beta_{12}+\beta_{13}+\beta_{23})
=2\times1\times2=4.
\]
However, by \eqref{ldpp}, this ratio equals $\det A=3$. Indeed, the two cycles $(1,2)$ and $(2,3)$ share vertex~2 and therefore cannot occur simultaneously in the same term of the determinant expansion. Their contributions to the determinant are additive, whereas their effects in \eqref{loglinear} are multiplicative.

Thus the joint distribution requires an additional three-way log-linear interaction, with coefficient $\log(3/4)$.
\end{exm}

Gouri\'eroux, Lu and Monfort (2026, Proposition~12) show that, near independence, the second-order Taylor expansion of the log probability of a DPP with a symmetric kernel has the form \eqref{loglinear}. Their proof extends directly to nonsymmetric kernels, with $\beta_{ij}=-a_{ij}a_{ji}/(a_{ii}a_{jj})$.}
}

\subsubsection{{CDPPs with full support}}
\label{sec:fullsupport}

{
{By Proposition~\ref{thm:tree}, a DPP with at most pairwise determinantal interactions can generate only pair-decomposable counts. Does the same restriction arise under pairwise log-linear interactions?

The analogue of Proposition~\ref{eigenvalueroot}~$i)$ for the log-linear model~\eqref{loglinear} is
\begin{equation}
\label{eq:loglinear-count}
p_k=e^\mu\sum_{s:n(s)=k}
\exp\left(\sum_{i\in s}\alpha_i+
\sum_{\substack{i<j\\i,j\in s}}\beta_{ij}\right),
\qquad k=0,\ldots,n.
\end{equation}
Thus the count distribution has full support.

Conversely, consider a count distribution with full support. In the representation of Proposition~\ref{prop:universal}, only $n+1$ of the $2^n$ possible configurations have positive probability. Can we generate the same count distribution with a DPP assigning positive probability to every configuration?

\begin{defn}
\label{def:arai}
A kernel $A$ belongs to the family of Arai (2021, equations (2) and (80)--(82)) if it admits a factorization
\[
A=FG^{-1},
\]
where $F$ and $G$ are strictly row diagonally dominant matrices with positive diagonal elements, that is,
\[
f_{ii}>\sum_{j\ne i}|f_{ij}|,\qquad
g_{ii}>\sum_{j\ne i}|g_{ij}|,\qquad i=1,\ldots,n.
\]
\end{defn}

All principal minors of such a kernel are positive [Johnson, Smith and Tsatsomeros (2020)]. By \eqref{ldpp}, every configuration therefore has positive probability.}

\begin{prop}
\label{prop:fullsupport}
\leavevmode
\begin{enumerate}[$i)$]
\item A distribution on $\{0,\ldots,n\}$ is the count distribution of a DPP in Arai's family if and only if it has full support.
\item A distribution on $\{0,\ldots,n\}$ is the count distribution of a log-linear model \eqref{loglinear} if and only if it has full support.
\end{enumerate}
\end{prop}

\begin{proof}
See Online Appendix~\ref{oa:fullsupport}.
\end{proof}

Thus the restriction to pair-decomposable counts does not arise under pairwise log-linear interactions.

}

\section{Statistical inference}
{\label{sec:inference}}
{This section estimates the components of a pair-decomposable distribution and introduces tests of the pair-decomposability and Poisson-binomial hypotheses.}

\setcounter{equation}{0}\def\theequation{\thesection.\arabic{equation}}

\subsection{The observations and the sufficient statistic}
\label{sec:suffstat}

We observe $T$ independent and identically distributed counts $Y_t$, $t=1,\ldots,T$, with distribution $p=(p_0,p_1,\ldots,p_n)'$.\vspace{1em}

\textbf{Assumption A.1.} $p_i>0$ for every $i=0,\ldots,n$.\vspace{1em}

\textbf{Assumption A.2.} $n$ is known.\vspace{1em}

Under Assumption A.1, the p.g.f. of $Y_t$ has degree exactly $n$ and the results of Section~{\ref{sec:decomp}} apply.

Under Assumptions A.1 and A.2, the vector of observed frequencies is a sufficient statistic:
$$
\hat{p}_T = ({\hat{p}_{0,T}}, \ldots, {\hat{p}_{n,T}})' \; \mbox{with}\; \hat{p}_{i,T} = \Frac{1}{T} \Sum^T_{t=1} {\mathbf{1}\{Y_t = i\}}, i = 0,\ldots, n.
$$
In finite samples, $T\hat{p}_T$ follows the multinomial distribution $\mathcal{M}(T,p)$.
As $T$ tends to infinity, $\hat{p}_T$ is consistent for $p$ and satisfies the following central limit theorem:
\begin{equation}
  \sqrt{T} (\hat{p}_T - p) \stackrel{d}{\rightarrow} N (0,\;{\operatorname{diag}(p)} - pp'),
  \label{asympt}
\end{equation}
where ${\operatorname{diag}(p)}$ denotes the $(n+1, n+1)$ diagonal matrix with the elements of the vector $p$ on the diagonal.\vspace{1em}

\subsection{Nested hypotheses and identification issues}
Let $H_G$ denote the general hypothesis, under which $p$ satisfies only Assumption A.1. For $J_0+2J_1=n$, let $H_{PD}(J_0,J_1)$ denote the hypothesis of a pair-decomposable distribution with $J_0$ Bernoulli and $J_1$ $\mathcal{B}(2,\pi)$ components, and let $H_{PD}$ denote the union of these hypotheses. The Poisson-binomial hypothesis is $H_{PB}=H_{PD}(n,0)$. These hypotheses are nested:
$$
H_{PB}\subset H_{PD}\subset H_G.
$$

For instance, when $n=3$, Proposition~\ref{prop:n3} gives $H_{PD}(3,0)$ as $\Delta_3\geq 0$ and $H_{PD}(1,1)$ as $\Delta_3<0$ and $D\geq 0$. Their union $H_{PD}$ is characterized by the single inequality $D\geq 0$.

By the uniqueness of the factorization \eqref{factorization}, the hypotheses $H_{PD}(J_0,J_1)$ are disjoint. Under $H_{PD}$, the count distribution identifies the orders $(J_0,J_1)$ and, up to permutation, the coefficients $\gamma_j$ and the pairs $(\gamma_{j1},\gamma_{j0})$ in this factorization. Outside $H_{PD}$, the components are in general not identified (Example~\ref{exm:two-decompositions}), and we estimate them only under $H_{PD}$.

\subsection{Estimation and model choice}
\label{sec:selection}
For given orders $(J_0,J_1)$, let $\gamma$ denote the vector of coefficients $\gamma_j$, $\gamma_{j1}$, $\gamma_{j0}$ in \eqref{factorization}. We estimate these coefficients separately for each admissible pair of orders and then select the orders by a model choice criterion.

The log-likelihood for $p$, divided by $T$, is:
\begin{equation}
	\label{loglike}
	L_T(p) = \sum_{i=0}^n \hat{p}_{i,T} \log p_i + \text{constant}.
\end{equation}
 
\begin{enumerate}[$i)$]
	\item Under the general hypothesis, the maximized log-likelihood is $\hat{L}_T=  \sum_{i=0}^n \hat{p}_{i,T} \log \hat{p}_{i,T}$.
	\item Under $H_{PD}(J_0,J_1)$, the constrained log-likelihood has supremum
	\[
	\hat L_T(J_0,J_1)=\sup_{\gamma}\sum_{i=0}^n\hat p_{i,T}\log p_i(\gamma),
	\]
	where $p_i(\gamma)$ is the coefficient of $z^i$ in the product in \eqref{factorization} normalized to one at $z=1$. The constraints on the coefficients are
	\[
	\gamma_j>0,\qquad \gamma_{j1}\geq 0,\qquad \gamma_{j0}>\frac{\gamma_{j1}^2}{4}.
	\]
	If $J_0=0$, Assumption~A.1 also requires $\sum_{j=1}^{J_1}\gamma_{j1}>0$.

	An advantage of this parametrization is that, for given orders, the constraints define a convex set and can be imposed directly in the numerical maximization. The corresponding set of probability vectors need not be convex, even for $n=3$.\footnote{For instance, by Proposition~\ref{prop:n3}, the probability vectors $(5,3,2,1)'/11$ and $(1,2,3,5)'/11$ both satisfy $H_{PD}(1,1)$, whereas their arithmetic mean gives $D=-1/44<0$.}

	When the supremum is attained, we denote by $\hat{\gamma}(J_0, J_1)$ a solution of the constrained optimization problem.
	The estimated p.g.f.'s of the components are obtained by substituting $\hat{\gamma}(J_0,J_1)$ into \eqref{factorization} and normalizing each factor to one at $z=1$.
\end{enumerate}	
All the hypotheses $H_{PD}(J_0,J_1)$ have $n$ free parameters, so that the AIC and BIC penalties do not distinguish them. We penalize instead the number of pairs, and select the orders that maximize $\hat{L}_T(J_0,J_1)-J_1\log T/(2T)$. Under $H_{PD}$, the selected orders are equal to the true orders with probability tending to one (Online Appendix~\ref{oa:orders}).

\begin{rem}
\label{rem:empiricalroots}
The approach above differs from the practice that consists in estimating the polynomial $\tilde{P}(z)$ by $\tilde{P}_T(z)=\sum_{i=0}^n \hat{p}_{i,T} z^i / \hat{p}_{n,T} $, and using a package to get a factorization of $\tilde{P}_T(z)$, and then the roots of $\tilde{P}_T(z)$. Then these estimated roots can be classified into real and complex conjugate roots, and the signs of their real parts used to check the condition in Proposition \ref{main} [see Briggs (1985a, Section~5) for an application to hemoglobin data]. This practice does not impose the constraints $\gamma_{j1}\geq 0$ on the factors in \eqref{factorization}. If an estimated $\gamma_{j1}$ is negative, the corresponding factor is not proportional to a p.g.f., and the practice gives no pair-decomposable estimate. Moreover, a negative estimate can result from sampling error even if the distribution is pair-decomposable, and the practice does not measure this uncertainty. The constrained estimator above and the tests of Section \ref{sec:tests} address both points.
\end{rem}

\subsection[Tests of the pair-decomposability and Poisson-binomial hypotheses]{{Tests of the {pair-decomposability}\\ and Poisson-binomial hypotheses}}
{\label{sec:tests}}
We test the hypotheses $H_{PD}$ and $H_{PB}$ against the general hypothesis $H_G$. Since $H_{PD}$ is the union of the hypotheses $H_{PD}(J_0,J_1)$, testing it does not require choosing the orders.

{
\subsubsection{Tests of pair-decomposability}

\noindent\textbf{The cases $n=3$ and $n=4$.} For $n=3$, Proposition \ref{prop:n3} gives the pair-decomposability hypothesis as $D=p_1p_2-p_0p_3\ge 0$. Let us consider the test of $H_0: D\ge 0$ against $H_1: D<0$. By \eqref{asympt} and the $\delta$-method, the estimator $\hat{D}_T=\hat{p}_{1,T}\hat{p}_{2,T}-\hat{p}_{0,T}\hat{p}_{3,T}$ has the following limiting behavior:
$$
\sqrt{T}(\hat{D}_T-D)\stackrel{d}{\rightarrow}N(0,\sigma^2_D),\;\; \sigma^2_D=g'(\operatorname{diag}(p)-pp')g, \;\; g=(-p_3,p_2,p_1,-p_0)'.
$$
The test rejects $H_0$ at level $\alpha$ if $\sqrt{T}\hat{D}_T/\hat{\sigma}_{D,T}<-z_{1-\alpha}$, where $\hat\sigma_{D,T}$ is obtained by replacing $p$ by $\hat p_T$ in $\sigma_D$, and $z_{1-\alpha}$ is the $(1-\alpha)$-quantile of the standard normal distribution.

Under $H_0$, the rejection probability tends to zero when $D>0$ and to $\alpha$ when $D=0$, so that the test statistic is not asymptotically pivotal. The asymptotic size of the test is the largest asymptotic rejection probability over $H_0$ [see Gouri\'eroux and Monfort (1995, Section 21.4.1)]. It is equal to $\alpha$ and is attained at the boundary $D=0$, which is the least favorable configuration.

This test is asymptotically equivalent to the likelihood ratio test of $H_0$. When $D=0$, the likelihood ratio statistic converges in distribution to the mixture $\frac{1}{2}\chi^2(0)+\frac{1}{2}\chi^2(1)$ [Gouri\'eroux, Holly and Monfort (1982)], where $\chi^2(0)$ denotes the point mass at zero. At $D=0$, the unrestricted estimator $\hat D_T$ falls on either side of zero with equal asymptotic probability. When $\hat D_T\geq 0$, the unrestricted estimate satisfies the constraint and the likelihood ratio statistic is zero. The critical value at the 5\% level is $z_{0.95}^2=2.71$.

For $n=4$, Corollary \ref{coro:bsid-low-degree} gives the pair-decomposability hypothesis as $\delta_3=p_1p_2p_3-p_0p_3^2-p_1^2p_4\geq 0$ under Assumption A.1, and the test of the case $n=3$ applies with $D$ replaced by $\delta_3$, and $g$ by the gradient $(-p_3^2,\,p_2p_3-2p_1p_4,\,p_1p_3,\,p_1p_2-2p_0p_3,\,-p_1^2)'$.\vspace{1em}

\noindent\textbf{General $n$.} The weak inequalities $\delta_k(P)\geq 0$ are necessary but not sufficient (Example \ref{exm:degree5}).\footnote{Note that Proposition \ref{prop:bsid-gcd} gives necessary and sufficient conditions, but a test based on them would lead to a nonstandard test statistic, since the number of inequalities to test depends on the degree of $\Gamma$, which is not a continuous function of $p$.} We therefore test pair-decomposability by the likelihood ratio statistic:
$$
\xi_T=2T[\hat{L}_T-\max_{J_0+2J_1=n}\hat{L}_T(J_0,J_1)],
$$
where the constrained supremum is computed over the factorization \eqref{factorization}, for all the admissible orders.

Let $K$ denote the integer part of $(n-1)/2$. Under Assumption A.1, $P$ has at most $K$ pairs of purely imaginary roots, counted with their multiplicities. This is immediate for odd $n$. For even $n$, $n/2$ such pairs would make $P$ an even polynomial, with $p_1=0$.

\begin{prop}\label{prop:lr-pd}
Let $n\geq 3$. Under Assumptions A.1, A.2 and the pair-decomposability hypothesis:
\begin{enumerate}[$i)$]
\item If all the roots of $P$ have negative real parts, $\xi_T$ converges to zero in probability.
\item If $P$ has a single pair of purely imaginary roots, and this pair is simple, $\xi_T$ converges in distribution to $\frac{1}{2}\chi^2(0)+\frac{1}{2}\chi^2(1)$.
\item In all cases, the limit distribution of $\xi_T$ is stochastically dominated by the mixture $\frac{1}{4}\chi^2(2K-3)+\frac{1}{2}\chi^2(2K-2)+\frac{1}{4}\chi^2(2K-1)$ if $n\geq 5$ is odd, and by the mixture $\frac{1}{2}\chi^2(2K-2)+\frac{1}{2}\chi^2(2K-1)$ otherwise. For odd $n\geq 5$, the bound is attained when $P$ has $K$ pairs of purely imaginary roots and these pairs coincide.
\end{enumerate}
\end{prop}
\begin{proof}
See Online Appendix \ref{oa:lr-pd}.
\end{proof}

In part $ii)$, the two conjugate roots have the same real part, so that there is a single inequality constraint, as in the case $n=3$. For $n\geq 5$, $P$ can have several pairs of purely imaginary roots, and these pairs may coincide, as in $P(z)=(1+z)(1+z^2)^2/8$. The limit distribution is then a mixture of more than two chi-squared distributions, with weights that can depend on $p$.

For $\alpha<1/2$, we use the $(1-\alpha)$-quantile of the bounding distribution in $iii)$ as the critical value, which avoids estimating these weights. For $n=3$ and $n=4$, $K=1$ and the bound is attained in $ii)$. The asymptotic size is therefore $\alpha$ for $n=4$ and for every odd $n$. For even $n\geq 6$, it is at most $\alpha$. Table~\ref{tab:crit} gives the critical values at the 5\% level.

\begin{table}[ht]
\begin{center}
\small
\begin{tabular}{lcccccc}
\hline
$n$ & 3 & 4 & 5 & 6 & 7 & 8\\
\hline
Pair-decomposability & 2.71 & 2.71 & 6.25 & 7.05 & 9.66 & 10.37\\
Poisson-binomial & 5.14 & 7.05 & 8.76 & 10.37 & 11.91 & 13.40\\
\hline
\end{tabular}
\caption{Critical values of the likelihood ratio tests at the 5\% level.}
\label{tab:crit}
\end{center}
\end{table}

\subsubsection{Tests of the Poisson-binomial hypothesis}
\label{sec:tests-pb}

For $n=3$, Proposition \ref{prop:n3} gives the Poisson-binomial hypothesis as $\Delta_3\geq 0$. A one-sided test can be based on the estimator $\hat\Delta_{3,T}$, obtained by replacing $p$ by $\hat p_T$ in $\Delta_3$, and on its $t$-ratio. If $P$ has a double root and a distinct simple root, the gradient of $\Delta_3$ on the simplex is nonzero, and the rejection probability tends to $\alpha$ as in the test on $D$. If $Y\sim\mathcal{B}(3,q)$, $P$ has a triple root and the gradient of $\Delta_3$ is zero. The $t$-ratio then converges in distribution to $-|U|/2$, where $U\sim N(0,1)$ (Online Appendix \ref{oa:tratio}). At the 5\% level, the rejection probability at the binomial distribution tends to $P(|U|>3.29)=0.001$. Therefore, the one-sided test has low power against distributions close to the binomial distribution.

The likelihood ratio test does not use the discriminant, and applies for any $n$. The test statistic is:
$$
\xi^{PB}_T=2T[\hat L_T-\hat L_T(n,0)],
$$
where the constrained supremum is computed over the factorization \eqref{factorization} with $J_1=0$.

\begin{prop}\label{prop:lr-pb}
Let $n\geq 3$. Under Assumptions A.1, A.2 and the Poisson-binomial hypothesis:
\begin{enumerate}[$i)$]
\item If the roots of $P$ are distinct, $\xi^{PB}_T$ converges to zero in probability.
\item If $Y\sim\mathcal{B}(n,q)$, $\xi^{PB}_T$ converges in distribution to $\frac{1}{2}\chi^2(n-2)+\frac{1}{2}\chi^2(n-1)$, for any $q\in(0,1)$.
\item If $Y$ is not binomial, the limit distribution of $\xi^{PB}_T$ is stochastically dominated by the mixture $\frac{1}{2}\chi^2(n-3)+\frac{1}{2}\chi^2(n-2)$.
\end{enumerate}
\end{prop}
\begin{proof}
See Online Appendix \ref{oa:lr-pb}.
\end{proof}

The least favorable configuration is therefore the binomial distribution, and the test that uses the $(1-\alpha)$-quantile of the mixture in $ii)$ has asymptotic size $\alpha$.

\subsubsection{A Monte Carlo study}

In Example~\ref{exm:which-loans}, a common shock affects two of the three loans, and the count is pair-decomposable. Let us now consider a common shock affecting all three loans. With probability $w$, the three loans default. Otherwise, they default independently, each with probability $q\in(0,1)$. The p.g.f. of the number of defaults is
\[
P(z)=(1-w)(1-q+qz)^3+wz^3,
\]
and the two determinants of Proposition~\ref{prop:n3} are
\[
\begin{aligned}
\Delta_3&=-27w^2(1-w)^2(1-q)^6,\\
D&=(1-w)(1-q)^3\big[8(1-w)q^3-w\big].
\end{aligned}
\]
As $w$ increases from 0 to 1, the count distribution goes through the three cases of Proposition~\ref{prop:n3}. It is the binomial distribution $\mathcal{B}(3,q)$ for $w=0$, pair-decomposable but not Poisson-binomial for $0<w\leq w^*$, and indecomposable for $w^*<w<1$, where $w^*=8q^3/(1+8q^3)$. We set $q=0.2$, so that $w^*\simeq0.0602$.

For each value of $w$ and of the number of observations $T$, we draw 5000 samples, and compute the rejection frequency of the test of $H_0:D\ge 0$ at the 5\% level. The results are reported in Table \ref{tab:mc}, together with $D$, the dispersion index $\operatorname{Var}(Y)/E(Y)$ and the sharp upper bound $\bar V_3(\mu)/\mu$ for pair-decomposable counts at the same mean (Section \ref{sec:dispersion}).

\begin{table}[ht]
\begin{center}
\small\setlength{\tabcolsep}{4pt}
\begin{tabular}{ccccccc}
\hline
$w$ & $D$ & $\operatorname{Var}(Y)/E(Y)$ & $\bar V_3(\mu)/\mu$ & $T=500$ & $T=2000$ & $T=10000$\\
\hline
0 & 0.0328 & 0.800 & 1.408 & 0.000 & 0.000 & 0.000\\
0.030 & 0.0159 & 0.942 & 1.350 & 0.000 & 0.000 & 0.000\\
0.0602 & 0.0000 & 1.044 & 1.296 & 0.047 & 0.052 & 0.050\\
0.075 & $-0.0075$ & 1.082 & 1.270 & 0.216 & 0.554 & 0.989\\
0.090 & $-0.0148$ & 1.113 & 1.245 & 0.515 & 0.964 & 1.000\\
0.120 & $-0.0287$ & 1.161 & 1.197 & 0.932 & 1.000 & 1.000\\
0.150 & $-0.0416$ & 1.190 & 1.150 & 0.998 & 1.000 & 1.000\\
\hline
\end{tabular}
\caption{Rejection frequencies of the one-sided test of $H_0:D\geq 0$ based on $\hat D_T$, at the 5\% level, in the common-shock model with $n=3$ and $q=0.2$. Each frequency is based on 5,000 replications.}
\label{tab:mc}
\end{center}
\end{table}

The empirical size is close to the nominal level at $w=w^*$, and power increases with $w$ and $T$. The variance of $Y$ exceeds the sharp bound $\bar V_3(\mu)$ only for $w>0.1334$. For $w=0.075$, $0.09$ and $0.12$, there exists a pair-decomposable distribution with the same mean and variance as $Y$ (Online Appendix~\ref{oa:sharp}). The test detects the common shock in these cases, with a rejection frequency of $96.4\%$ for $w=0.09$ and $T=2{,}000$.

Table \ref{tab:mcpb} compares the two tests of the Poisson-binomial hypothesis for small values of $w$.

\begin{table}[ht]
\begin{center}
\small\setlength{\tabcolsep}{5pt}
\begin{tabular}{ccccccc}
\hline
 & \multicolumn{3}{c}{One-sided test on $\hat\Delta_{3,T}$} & \multicolumn{3}{c}{Likelihood ratio test}\\
$w$ & $T=500$ & $T=2000$ & $T=10000$ & $T=500$ & $T=2000$ & $T=10000$\\
\hline
0 & 0.002 & 0.002 & 0.001 & 0.038 & 0.050 & 0.053\\
0.0025 & 0.001 & 0.003 & 0.066 & 0.087 & 0.193 & 0.663\\
0.005 & 0.001 & 0.028 & 0.581 & 0.187 & 0.533 & 0.995\\
0.010 & 0.011 & 0.306 & 1.000 & 0.460 & 0.959 & 1.000\\
0.020 & 0.155 & 0.973 & 1.000 & 0.895 & 1.000 & 1.000\\
\hline
\end{tabular}
\caption{Rejection frequencies of the tests of the Poisson-binomial hypothesis at the 5\% level in the common-shock model with $n=3$ and $q=0.2$. Each frequency is based on 5,000 replications.}
\label{tab:mcpb}
\end{center}
\end{table}

At $w=0$, the empirical size of the likelihood ratio test is close to the nominal level, while the one-sided test almost never rejects. The likelihood ratio test is also more powerful. With 2,000 observations, a common shock of probability $w=0.01$ is detected in $95.9\%$ of samples by the likelihood ratio test and in $30.6\%$ by the one-sided test.

All the positive values of $w$ in Table \ref{tab:mcpb} are smaller than $w^*$. Rejecting the Poisson-binomial hypothesis then excludes three independent loans, but the same count distribution can be generated by a single loan and an independent pair of loans. The count reveals that the three loans form a single dependent group only when $w>w^*$ (Proposition~\ref{prop:groups}).


\section{Applications to cyber and insurance risks}
\label{sec:applications}

In this section we apply the analysis to two datasets with $n=5$ units. The binary variables are observed in both datasets, so that the conclusions drawn from the count can be compared with their joint distribution. The first dataset concerns the data breaches reported in Massachusetts in 2024 and 2025. An organization that holds personal information about residents of this state must notify the state authorities when an unauthorized person acquires or uses this information. The list of notifications is published every year.\footnote{\emph{Data Breach Notification Reports} for 2024 and 2025, Office of Consumer Affairs and Business Regulation of Massachusetts. The obligation to notify is set by Chapter 93H of the Massachusetts General Laws.} It gives the type of the organization and the number of residents affected. It also indicates, by yes or no, whether the breach exposed each of five categories of information, namely Social Security numbers, medical records, financial account numbers, driver's license numbers, and credit or debit card numbers. The five categories are the same in both years.

We observe $T=4{,}484$ notifications.\footnote{We omit six notifications with incomplete entries.} For notification $t$, let $X^*_{i,t}=1$ if category $i$ was exposed, and $X^*_{i,t}=0$ otherwise. The units are the five categories, and the count $Y_t=\sum_{i=1}^5X^*_{i,t}$ is the number of categories exposed. Table~\ref{tab:breach-data} shows five notifications. For instance, notification 2025-8 affects two residents and reports the exposure of all five categories, so that $Y_t=5$.

\begin{table}[!htbp]
\centering
\small
\setlength{\tabcolsep}{2.5pt}
\renewcommand{\arraystretch}{1.1}
\begin{tabular*}{\linewidth}{@{\extracolsep{\fill}}llrcccccc@{}}
\hline
Number & Organization & Residents & Social & Medical & Financial & Driver's & Card & $Y_t$\\
 & & affected & Security & records & account & license & & \\
\hline
2024-7 & Bank & 1 & yes & no & yes & yes & yes & 4\\
2024-11 & Health care & 1 & no & yes & no & no & no & 1\\
2025-7 & Retail & 1 & no & no & no & no & no & 0\\
2025-8 & Other & 2 & yes & yes & yes & yes & yes & 5\\
2025-13 & Health care & 21 & yes & yes & no & no & no & 2\\
\hline
\multicolumn{3}{@{}l}{Proportion, all notifications} & 74.5\% & 19.2\% & 38.7\% & 32.5\% & 21.3\% & \\
\hline
\end{tabular*}
\caption{Example of five notifications, and the proportion of the 4,484 notifications in which each category is exposed.}
\label{tab:breach-data}
\end{table}

The second dataset concerns $T=13{,}716$ French motor insurance policies.\footnote{File \texttt{freMPL6} of the R package \emph{CASdatasets} by C.~Dutang and A.~Charpentier (2026), version 1.2-1. We retain the policies starting on January~1, 2004.} For each policy, we observe the numbers of claims of five types over the preceding four years, namely at-fault claims, not-at-fault claims, parking damage, fire or theft, and windshield damage. The average number of claims per policy ranges from 0.08 for fire or theft to 0.38 for windshield damage. The units are the five types of claims, with $X^*_{i,t}=1$ if policy $t$ has at least one claim of type $i$, and $X^*_{i,t}=0$ otherwise. The count $Y_t$ is the number of different types of claims on the policy.

In both examples, an insurer is interested in the large values of $Y_t$. A breach is more severe when several categories are exposed, since the pieces of information can be combined to impersonate a person. On a motor policy, the losses due to different types of claims add up.

We ask whether simple models of the dependence between the units can reproduce the distribution of $Y_t$. If the five binary variables are independent, or more generally follow a DPP with a symmetric kernel, $Y_t$ satisfies $H_{PB}$. If they form mutually independent groups of at most two variables, or more generally follow a DPP with a kernel $A=\Sigma+\Omega$ of the form \eqref{nonsydpp}, $Y_t$ satisfies $H_{PD}$. Rejecting $H_{PD}$ thus excludes all these models. We apply the likelihood ratio tests of Section~\ref{sec:tests}, treating the observations in each dataset as independent and identically distributed. For $n=5$, the critical values at the 5\% level are 8.76 for $H_{PB}$ and 6.25 for $H_{PD}$ (Table~\ref{tab:crit}).

Table~\ref{tab:app-counts} compares the observed distribution of $Y_t$ with the distributions implied by three models. The Poisson-binomial and pair-decomposable distributions are fitted to the count by maximum likelihood. The third model is a DPP for the five binary variables with a kernel $A=\Sigma+\Omega$. We estimate it by maximum likelihood from the set of units with $X^*_{i,t}=1$, and not only from their number. The implied probability of $Y_t=k$ is the sum of the estimated probabilities of all the sets of $k$ units.

\begin{table}[!htbp]
\centering
\small
\setlength{\tabcolsep}{4pt}
\renewcommand{\arraystretch}{1.1}
\begin{tabular*}{\linewidth}{@{\extracolsep{\fill}}lrrrrrr@{}}
\hline
Value of $Y_t$ & 0 & 1 & 2 & 3 & 4 & 5\\
\hline
\multicolumn{7}{@{}l}{\emph{Data breaches} ($T=4{,}484$)}\\
Observed & 148 & 2,056 & 1,161 & 643 & 341 & 135\\
Poisson-binomial & 202.6 & 1,478.6 & 1,756.6 & 845.9 & 185.0 & 15.3\\
Pair-decomposable & 146.7 & 1,957.2 & 1,203.9 & 800.3 & 299.4 & 76.5\\
DPP with $A=\Sigma+\Omega$ & 166.6 & 1,885.7 & 1,212.0 & 887.2 & 287.9 & 44.6\\
\hline
\multicolumn{7}{@{}l}{\emph{Motor insurance} ($T=13{,}716$)}\\
Observed & 4,749 & 5,364 & 2,783 & 727 & 91 & 2\\
Poisson-binomial & 4,589.9 & 5,617.1 & 2,749.7 & 673.0 & 82.4 & 4.0\\
Pair-decomposable & 4,749.0 & 5,364.0 & 2,783.0 & 727.0 & 91.0 & 2.0\\
DPP with $A=\Sigma+\Omega$ & 4,748.6 & 5,370.0 & 2,775.3 & 728.7 & 88.8 & 4.7\\
\hline
\end{tabular*}
\caption{Observed numbers of notifications and policies by value of $Y_t$, and numbers implied by the three models.}
\label{tab:app-counts}
\end{table}

The variance of $Y_t$ is 1.29 for the data breaches and 0.82 for the motor policies. In both cases, it is larger than the upper bound of Proposition~\ref{thm:bsid-dispersion} for Poisson-binomial counts (1.17 and 0.79, respectively), and smaller than the bound for pair-decomposable counts (2.34 and 1.58).

For the data breaches, we reject both $H_{PB}$ ($\xi^{PB}_T=953.40$) and $H_{PD}$ ($\xi_T=81.58$).\footnote{The law requires a notification only if the breach exposes one of the categories other than medical records. Breaches exposing none of these four categories, for which $Y_t\leq 1$, are therefore largely absent from the list. The rejection of $H_{PD}$ does not depend on this rule, since $\xi_T$ remains above 79 for any number of notifications with $Y_t=0$ and any number of notifications with $Y_t=1$ larger than the observed one.} The three models underestimate the frequency of the most severe breaches. All five categories are exposed in 3.0\% of the notifications, compared with 0.3\% for the Poisson-binomial distribution, 1.7\% for the pair-decomposable distribution and 1.0\% for the DPP. The rejection of $H_{PD}$ also indicates that at least three categories belong to the same dependent group.

For the motor policies, we reject $H_{PB}$ ($\xi^{PB}_T=23.79$) but not $H_{PD}$. The Poisson-binomial distribution implies 759 policies with at least three types of claims, against 820 observed. The empirical distribution of $Y_t$ is pair-decomposable, so that $\xi_T=0$ and the fit is exact. The conclusions on $H_{PB}$ and $H_{PD}$ are the same for the 11,534 policies with at most one claim of each type, for which the binary variables coincide with the numbers of claims ($\xi^{PB}_T=24.90$ and $\xi_T=0$). The DPP also fits the joint distribution of the five binary variables well. The likelihood ratio statistic of this model against an unrestricted distribution is 5.60, with a critical value of 18.3.\footnote{This asymptotic critical value is the 95\% quantile of the $\chi^2(10)$ distribution. The unrestricted distribution has $2^5-1=31$ free parameters, and the DPP has $25-4=21$. The kernel has 25 elements, but $A$ and $DAD^{-1}$ generate the same DPP for every invertible diagonal matrix $D$ (Example~\ref{exm:three-loans}), and $D$ matters only up to a scalar factor.} By contrast, mutually independent groups of at most two types do not fit this distribution. The smallest statistic over the 15 partitions of the types into two pairs and a single type is 100.0, with a critical value of 36.4.

\section{Concluding remarks}
\label{sec:conclusion}

What does the distribution of a count reveal about the dependence among the units? We have studied this question through three nested classes of count distributions, namely the Poisson-binomial distributions, the pair-decomposable distributions, and all the distributions on $\{0,\ldots,n\}$. The first two classes are characterized by the location of the roots of the p.g.f. and by determinantal conditions on the probabilities, which can be tested from count data alone. Within the pair-decomposable class, the decomposition into indecomposable components is unique.

{\emergencystretch=3em Rejection of the Poisson-binomial hypothesis provides evidence against independent units and symmetric DPP kernels. Rejection of pair-decomposability provides evidence against mutually independent groups of at most two units, and against all DPP kernels whose symmetric part is positive semidefinite. Every kernel generating a count distribution that is not pair-decomposable contains a directed cycle of length at least three. By contrast, pairwise log-linear interactions generate every count distribution with full support.\par}

{\emergencystretch=1em Our analysis could be extended to time series of counts. In the binomial autoregressive model of \mbox{McKenzie (1985)},
\[
Y_t=\alpha\circ Y_{t-1}+\beta\circ(n-Y_{t-1}),
\]
where $\alpha\circ m$ denotes a binomial variable with parameters $m$ and $\alpha$, and the two thinning operations are independent. The stationary distribution is binomial. Conditional on $Y_{t-1}=m$, $Y_t$ is the sum of independent $\mathcal{B}(m,\alpha)$ and $\mathcal{B}(n-m,\beta)$ variables, and is therefore Poisson-binomial. It would be of interest to find thinning operators for which the conditional distribution is pair-decomposable and the stationary distribution remains binomial.}
}

\section*{Online appendix} 
\setcounter{equation}{0}\def\theequation{a.\arabic{equation}}
\setcounter{subsection}{0}\renewcommand{\thesubsection}{OA.\arabic{subsection}}

\subsection{Proof of Proposition \ref{thm:bsid-dispersion}}
\label{oa:dispersion}
\begin{proof}
{If $\mu=0$, the nonnegative count $Y$ is zero almost surely and the bound holds with equality. Suppose $\mu>0$.} We can omit the components that are identically zero, so that $n_j\geq 1$. Let $m_j=E({Y_j})$, so that $\sum_j m_j=\mu$. Since $0\leq {Y_j}\leq n_j$, we have ${Y_j^2}\leq n_j{Y_j}$, which gives the variance bound:
$$
\operatorname{Var}({Y_j})\leq n_jm_j-m_j^2=n_jm_j\left(1-\frac{m_j}{n_j}\right)\leq c\,m_j\left(1-\frac{m_j}{n_j}\right).
$$
The {Cauchy-Schwarz} inequality gives the lower bound:
$$
\sum_{j=1}^{J}\frac{m_j^2}{n_j}\geq \frac{\left(\sum_{j=1}^{J}m_j\right)^2}{\sum_{j=1}^{J}n_j}\geq \frac{\mu^2}{n}.
$$
Summing the variance bounds and using the independence of the components gives:
$$
\operatorname{Var}(Y)=\sum_{j=1}^{J}\operatorname{Var}({Y_j})\leq c\mu-c\sum_{j=1}^{J}\frac{m_j^2}{n_j}\leq c\mu-\frac{c\mu^2}{n}.
$$
For $i)$ and $ii)$, the decompositions of $Y$ into independent Bernoulli variables, and into independent Bernoulli and $\mathcal{B}(2,\pi)$ variables (Proposition \ref{main}), satisfy the assumptions with $c=1$ and $c=2$, respectively, since the maximum values of their components sum up to at most $n$.
\end{proof}

{
\subsection{Sharp variance bound for $n=3$}
\label{oa:sharp}
For $n=3$, any pair-decomposable count can be written as $Y=Y_1+Y_2$, where $Y_1$ is Bernoulli with mean $r$ and $Y_2$ is an independent count on $\{0,1,2\}$ with mean $\mu-r$. Since $Y_2^2\leq 2Y_2$,
\[
\operatorname{Var}(Y)\leq r(1-r)+(\mu-r)(2-\mu+r)
=\bar V_3(\mu)-2(r-r^*)^2,
\]
where $r^*=(\mu-1/2)/2$ and $\bar V_3(\mu)$ is given in Section~\ref{sec:dispersion}. For $1/2\leq\mu\leq5/2$, the bound is attained by taking $r=r^*$ and $Y_2=2Z$, where $Z$ is Bernoulli with mean $(\mu-r)/2$ and independent of $Y_1$.

For the means $1/2<\mu<1$ in Table~\ref{tab:mc}, increasing $r$ from $r^*$ to $\mu$ in this construction keeps the mean fixed and decreases the variance continuously from $\bar V_3(\mu)$ to $\mu(1-\mu)$, the minimum since $Y^2\geq Y$.}

{
\subsection{Proof of Corollary \ref{coro:bsid-low-degree}}
\label{oa:low-degree}
\begin{proof}
{For $n=3$, $\delta_2(P)=p_1p_2-p_0p_3=D$. The first two cases of Proposition \ref{prop:n3} give precisely the pair-decomposable distributions, and the third occurs if and only if $D<0$.

For $n=4,5$, the weak Hurwitz inequalities are necessary by Section \ref{sec:signs}. We prove the first alternative for each degree and then treat the two remaining cases together.

\medskip
\noindent\textit{Degree four.} The relevant Hurwitz minors are:
\[
\delta_2(P)=p_2p_3-p_1p_4,\qquad
\delta_3(P)=p_1\delta_2(P)-p_0p_3^2.
\]
Suppose $p_1+p_3>0$ and $\delta_3(P)\geq 0$. If $p_3=0$, then $\delta_3(P)=-p_1^2p_4<0$, a contradiction. Thus $p_1\delta_2(P)\geq p_0p_3^2>0$, so $p_1,p_2$ and $\delta_2(P)$ are positive. If $\delta_3(P)>0$, the Li\'enard-Chipart criterion (Proposition \ref{hurwitz}) applies. If $\delta_3(P)=0$, set $b=p_1/p_3$. Then $P$ factors as follows:
\[
P(z)=(z^2+b)(p_4z^2+p_3z+p_0/b).
\]
The first factor has purely imaginary roots and the second has roots with negative real parts. Thus, $Y$ is pair-decomposable in both cases.

\medskip
\noindent\textit{Degree five.} Let $v=p_1p_4-p_0p_5$. Expanding the fourth Hurwitz minor along its last column gives:
\[
\delta_2(P)=p_3p_4-p_2p_5,\qquad
\delta_4(P)=(p_1p_2-p_0p_3)\delta_2(P)-v^2.
\]
Suppose $\delta_2(P)>0$ and $\delta_4(P)\geq 0$. Then $p_3,p_4>0$. If $\delta_4(P)>0$, then $p_1p_2>p_0p_3$, so all coefficients are positive and the Li\'enard-Chipart criterion applies.

If $\delta_4(P)=0$, use the identities:
\[
p_4P_o(u)-p_5P_e(u)=\delta_2(P)u+v,\qquad
\delta_2(P)^2P_e\big(-v/\delta_2(P)\big)=-p_4\delta_4(P).
\]
Thus, $-b=-v/\delta_2(P)$ is a common root of $P_e$ and $P_o$, and $b>0$ since $P_e$ has no nonnegative root. The first identity implies that $\Gamma(u)=u+b$. The quotient is:
\[
P_s(z)=p_5z^3+p_4z^2+\frac{p_1}{b}z+\frac{p_0}{b}.
\]
It has $\delta_2(P_s)=v/b=\delta_2(P)>0$. Its other leading principal minors are $p_4$ and $(p_0/b)\delta_2(P_s)$, both positive. Proposition \ref{prop:bsid-gcd} therefore gives the result.

\medskip
\noindent\textit{The second alternative for each degree.} For $n=4$, if $p_1=p_3=0$, then $P(z)=P_e(z^2)$. For $n=5$, if $\delta_2(P)=0$, the necessary inequality $\delta_4(P)=-v^2\geq 0$ forces $\delta_4(P)=v=0$. Hence $p_1p_4=p_0p_5>0$ and $p_4P_o=p_5P_e$, so $P(z)=(1+p_5z/p_4)P_e(z^2)$. In both cases, we have:
\[
\Gamma(u)=P_e(u)/p_4,\qquad P_e(u)=p_0+p_2u+p_4u^2.
\]
The quotient $P_s$ is constant or has a single negative root. By Proposition \ref{prop:bsid-gcd}, $Y$ is pair-decomposable if and only if $P_e$ has real roots, that is, $p_2^2\geq 4p_0p_4$.}
\end{proof}

\subsection{Proof of Proposition \ref{eigenvalueroot}}
\label{oa:dpp-count}
\begin{proof}
{Part $i)$ follows from \eqref{ldpp}. Since $\det(zA_s)=z^{n(s)}\det A_s$, applying \eqref{allprincipalminors} to $zA$ and using $i)$ gives $ii)$. The factorization $\det(Id+zA)=\prod_{i=1}^n(1+z\lambda_i)$ gives the stated relation between the roots of the p.g.f. $P(z)$ and the eigenvalues $\lambda_i$ of $A$.}
\end{proof}

}

{
\subsection{Proof of Proposition \ref{prop:groups}}
\label{oa:groups}
\begin{proof}
For a partition of the units into mutually independent groups, $P$ is the product of the p.g.f.'s of the group counts. Since $p_0p_n>0$, each group count is zero with positive probability and equal to the group size with positive probability. Each of these p.g.f.'s is therefore nonconstant, and ${g(\mathcal{L}(X^*))}\leq J_{\max}$.

Conversely, let $1\leq k\leq J_{\max}$. Consider a factorization of $P$ into $J_{\max}$ nonconstant p.g.f.'s, and group its factors into $k$ nonempty products $Q_1,\ldots,Q_k$. Since $p_0p_n>0$, each $Q_\ell$ has positive constant and leading coefficients. By Proposition~\ref{prop:universal}, $Q_\ell$ is the p.g.f. of the count of a DPP on $\deg Q_\ell$ units whose indicators are pairwise positively correlated. The block-diagonal matrix with these $k$ kernels on its diagonal has dimension $\deg P=n$. Since its principal minors factorize across blocks, \eqref{ldpp} makes the blocks mutually independent, and the p.g.f. of the count is $Q_1\cdots Q_k=P$. Two positively correlated units cannot belong to different independent groups, so that no partition into independent groups splits a block. Hence ${g(\mathcal{L}(X^*))}=k$.
\end{proof}
}

{
\subsection{Proof of {Proposition} \ref{thm:tree}}
\label{oa:tree}
\begin{proof}
{
We first prove part $ii)$. Form $\widetilde A$ by setting $a_{ij}$ to zero whenever $i\ne j$ and $a_{ji}=0$. Since every directed cycle has length two, no deleted arc lies on a cycle. Hence no deleted entry occurs in a nonzero term of the permutation expansion of any principal minor, and $\det\widetilde A_s=\det A_s$ for every $s$.

Replace each remaining pair of opposite arcs by a single undirected edge. The resulting graph is a forest, since any undirected cycle could be oriented to give a directed cycle of length at least three in $\mathcal G(A)$. In each tree choose a root, set its diagonal factor to one and, proceeding from each parent $i$ to its child $j$, set
\[
d_j=d_i\sqrt{\frac{|a_{ij}|}{|a_{ji}|}}.
\]
The unique path from the root to each vertex determines all the $d_i>0$.

Put $D=\operatorname{diag}(d_1,\ldots,d_n)$ and $B=D\widetilde A D^{-1}$. For every subset $s$, $B_s=D_s\widetilde A_s D_s^{-1}$, so $\det B_s=\det A_s$. Thus $B$ is a $P_0$-matrix and generates the same DPP as $A$ by \eqref{ldpp}.

On each edge, $b_{ij}=d_i a_{ij}/d_j$ and $b_{ji}=d_j a_{ji}/d_i$ have equal absolute values. Write $B=\Sigma+\Omega$, where $\Sigma=(B+B')/2$ and $\Omega=(B-B')/2$. Taking the symmetric part retains the edges with $b_{ij}=b_{ji}$ and removes those with $b_{ij}=-b_{ji}$. In a forest, removing an edge disconnects its endpoints. Hence, for each connected component $t$ of the remaining graph, $\Sigma_t=B_t$. This symmetric principal submatrix of $B$ has nonnegative principal minors and is therefore SPSD. Up to permutation, $\Sigma$ is block diagonal with these blocks, so it too is SPSD.}

{For part $i)$, suppose (a) holds. Take any kernel $A$ generating the count distribution (Proposition~\ref{prop:universal}). Its eigenvalues have nonnegative real parts by Propositions~\ref{main} and~\ref{eigenvalueroot}. Apply the block construction of Section~\ref{sec:independent-groups} to $A$, counting multiplicities and including the $n-\deg P$ zero eigenvalues. Since the eigenvalues have nonnegative real parts, each block has nonnegative principal minors. Their direct sum is therefore a kernel with the same spectrum as $A$, and hence the same count distribution by \eqref{pgf}.

Every cycle lies within one block, so (b) implies (c). Under (c), part $ii)$ gives the same DPP with kernel $B=\Sigma+\Omega$. If $Bx=\lambda x$ with $x\ne 0$, then $\operatorname{Re}(\lambda)\,x^*x=x^*\Sigma x\geq 0$, which gives (a) by Propositions~\ref{main} and~\ref{eigenvalueroot}.}
\end{proof}
}

{
\subsection{Proof of Proposition \ref{prop:fullsupport}}
\label{oa:fullsupport}
\begin{proof}
{By Section~\ref{sec:fullsupport}, every configuration has positive probability under a DPP in Arai's family, so that its count has full support.}

Conversely, let $p_k>0$ for $k=0,\ldots,n$ and order the units arbitrarily. Let $0<\varepsilon<1$, $\theta=\sqrt{1-\varepsilon}$ and $b_1,\ldots,b_n>0$. Let $F$ be the $(n,n)$ matrix with diagonal elements $f_{ii}=b_i$, elements $f_{i,i+1}=-\theta b_i$ for $i<n$, and zeros elsewhere. Let $G$ be the matrix with unit diagonal, elements $g_{i+1,i}=-\theta$ for $i<n$, and zeros elsewhere. Both matrices are strictly row diagonally dominant with positive diagonal elements, and $\det G=1$. Then $A=FG^{-1}$ belongs to Arai's family (Section~\ref{sec:fullsupport}).

\medskip
\noindent\textit{Principal minors.} Let $H(s)$ be obtained from $G$ by replacing the rows indexed by $s$ with the corresponding rows of $F$. Since $\det G=1$ and $H(s)G^{-1}$ agrees with the identity outside these rows, $\det A_s=\det H(s)$. Let $x_i=\mathbf{1}\{i\in s\}$. Dividing each selected row by $b_i$ gives a tridiagonal matrix $T$ with unit diagonal. Put $u_i=t_{i,i+1}t_{i+1,i}=\theta^2 x_i(1-x_{i+1})$. The leading principal minors satisfy $d_0=d_1=1$ and $d_{i+1}=d_i-u_i d_{i-1}$ for $1\leq i<n$. If $u_i\neq0$, then $d_i=d_{i-1}$, by the initial conditions for $i=1$ and because $u_{i-1}=0$ for $i>1$. Hence $d_{i+1}=\varepsilon d_i$ when $u_i\neq0$ and $d_{i+1}=d_i$ otherwise. Restoring the row factors gives:
$$
\det A_s=\prod_{i=1}^n b_i^{x_i}\,\varepsilon^{k(s)},\qquad k(s)=\sum_{i=1}^{n-1}x_i(1-x_{i+1}).
$$
All the principal minors of $A$ are positive, and the DPP based on $A$ gives positive probability to every {configuration}.

\medskip
\noindent\textit{Log-linear form.} Since $k(s)=\sum_{i=1}^{n-1}x_i-\sum_{i=1}^{n-1}x_ix_{i+1}$, we obtain the log determinant:
$$
\log\det A_s=\sum_{i=1}^n x_i\log b_i+\log\varepsilon\sum_{i=1}^{n-1}x_i-\log\varepsilon\sum_{i=1}^{n-1}x_ix_{i+1}.
$$
Since $P(S=s)=\det A_s/\det(Id+A)$, the DPP based on $A$ satisfies \eqref{loglinear} with $\alpha_i=\log b_i+\log\varepsilon$ for $i<n$, $\alpha_n=\log b_n$, $\beta_{i,i+1}=-\log\varepsilon>0$, $\beta_{ij}=0$ for $|i-j|\geq2$, and $\mu=-\log\det(Id+A)$.

\medskip
\noindent\textit{Count distribution.} Let $E_k(b,\varepsilon)=\sum_{s:n(s)=k}\det A_s$, a polynomial in $(b,\varepsilon)$. At $\varepsilon=0$, among sets of size $k$, only the set $s=\{n-k+1,\ldots,n\}$ has $k(s)=0$, so that $E_k(b,0)=b_{n-k+1}\cdots b_n$. Let $b^0_{n-k+1}=p_k/p_{k-1}$, $k=1,\ldots,n$, so that $E_k(b^0,0)=p_k/p_0$. The Jacobian matrix of $(\log E_1,\ldots,\log E_n)$ with respect to $(\log b_n,\ldots,\log b_1)$ at $(b^0,0)$ is lower triangular with unit diagonal. By the implicit function theorem, for $\varepsilon>0$ small enough, there exist $b_i(\varepsilon)>0$ such that $E_k\big(b(\varepsilon),\varepsilon\big)=p_k/p_0$ for $k=1,\ldots,n$. Since $E_0=1$, \eqref{pi} shows that the count of the DPP based on $A$ has the distribution $(p_0,\ldots,p_n)$. This proves $i)$. Since this DPP satisfies \eqref{loglinear}, it also proves that every distribution with full support is the count distribution of a log-linear model. The converse follows from \eqref{eq:loglinear-count}. As $\varepsilon$ tends to zero, $P(S=s)$ tends to $p_m$ for $s=\{n-m+1,\ldots,n\}$ and to zero for the other sets, which is the DPP of Proposition \ref{prop:universal}.
\end{proof}


}

{\emergencystretch=1em
\subsection{Selection of the orders}
\label{oa:orders}
We show that, under Assumptions A.1, A.2 and $H_{PD}$, the orders selected in Section \ref{sec:selection} are equal to the true orders with probability tending to one.
\begin{proof}
Let $(J_0,J_1)$ denote the true orders and $(J_0',J_1')$ other orders with $J_0'+2J_1'=n$. For a distribution $\tilde p$ on $\{0,\ldots,n\}$, let $KL(\hat p_T,\tilde p)=\sum_{i=0}^n\hat p_{i,T}\log(\hat p_{i,T}/\tilde p_i)$. Since $p$ satisfies $H_{PD}(J_0,J_1)$, we have:
$$
0\leq \hat L_T-\hat L_T(J_0,J_1)\leq KL(\hat p_T,p).
$$
Under Assumption A.1, $2T\,KL(\hat p_T,p)$ converges in distribution to $\chi^2(n)$, so that $KL(\hat p_T,p)$ is of order $1/T$ in probability.
\begin{enumerate}[$i)$]
\item Let $J_1'>J_1$. Since $\hat L_T(J_0',J_1')\leq\hat L_T$, the difference $\hat L_T(J_0',J_1')-\hat L_T(J_0,J_1)$ is at most $KL(\hat p_T,p)$. The difference between the penalties is at least $\log T/(2T)$. The probability that $(J_0',J_1')$ is preferred to $(J_0,J_1)$ therefore tends to zero.
\item Let $J_1'<J_1$. Since $p_n>0$, the roots of the p.g.f. are continuous functions of the probabilities in a neighborhood of $p$. As $P$ has $J_1$ pairs of nonreal roots, the p.g.f. of any distribution close enough to $p$ has at least $J_1$ such pairs. Hence there exists $\varepsilon>0$ such that $\sum_{i=0}^n|\tilde p_i-p_i|\geq2\varepsilon$ for every $\tilde p$ satisfying $H_{PD}(J_0',J_1')$. With probability tending to one, $\sum_{i=0}^n|\hat p_{i,T}-p_i|\leq\varepsilon$, and Pinsker's inequality gives:
$$
\hat L_T-\hat L_T(J_0',J_1')=\inf_{\tilde p}KL(\hat p_T,\tilde p)\geq\frac{\varepsilon^2}{2},
$$
where the infimum is over the distributions $\tilde p$ satisfying $H_{PD}(J_0',J_1')$. Since $\hat L_T-\hat L_T(J_0,J_1)$ and the penalties tend to zero, the probability that $(J_0',J_1')$ is preferred to $(J_0,J_1)$ tends to zero.
\end{enumerate}
The result follows, since the number of possible orders is finite.
\end{proof}}

{
\subsection{A lemma for Propositions \ref{prop:lr-pd} and \ref{prop:lr-pb}}
\label{oa:lr}
Let $\mathcal{F}$ denote either the pair-decomposable family or the Poisson-binomial family, and let $p\in\mathcal{F}$ satisfy Assumption A.1. The limit distribution of the likelihood ratio statistic depends on the directions in which $p$ can move within $\mathcal{F}$. We call $p$ the reference distribution. Let $p(\varepsilon)\in\mathcal{F}$ denote a perturbed distribution, with $p(0)=p$, and $p(\varepsilon)-p$ the perturbation. A vector $\tau$ is called a tangent direction at $p$ if it is the limit of $[p(\varepsilon_\nu)-p]/\varepsilon_\nu$ for some sequence of positive numbers $\varepsilon_\nu$ tending to zero and corresponding distributions $p(\varepsilon_\nu)\in\mathcal{F}$. Let $\mathcal{C}$ denote the set of tangent directions at $p$.

\begin{lm}\label{lm:cone}
Suppose that $\mathcal{C}$ is defined by $e$ linear equalities and $r$ linear inequalities, all linearly independent. Suppose also that each $\tau\in\mathcal{C}$ is the right derivative at $\varepsilon=0$ of a path $p(\varepsilon)\in\mathcal{F}$, $\varepsilon\geq 0$, with $p(0)=p$. Then the likelihood ratio statistic for testing $p\in\mathcal{F}$ converges in distribution to a mixture of $\chi^2(e),\ldots,\chi^2(e+r)$. This limit is equal to:
\begin{enumerate}[$i)$]
\item $\chi^2(e)$, if $r=0$;
\item $\frac{1}{2}\chi^2(e)+\frac{1}{2}\chi^2(e+1)$, if $r=1$;
\item $w\chi^2(e)+\frac{1}{2}\chi^2(e+1)+(\frac{1}{2}-w)\chi^2(e+2)$ for some $w\in[0,1/2]$, if $r=2$.
\end{enumerate}
If $r\geq 1$, the limit is stochastically dominated by the mixture $\frac{1}{2}\chi^2(e+r-1)+\frac{1}{2}\chi^2(e+r)$.
\end{lm}

\begin{proof}
The constrained maximum likelihood estimator of $p$ is consistent. By Theorem 2.6 of Drton (2009), the likelihood ratio statistic converges in distribution to the squared distance between a Gaussian vector $Z$ and the set $\mathcal{C}$, where the variance of $Z$ is the inverse of the Fisher information matrix and the distance is defined by this matrix. A linear change of variables makes $Z$ standard normal and does not modify $e$ and $r$.

The squared distance is the sum of two independent terms. The first term is the squared distance between $Z$ and the linear subspace defined by the $e$ equalities. It follows $\chi^2(e)$. The second term is the squared distance, within this subspace, to the set defined by the $r$ inequalities. It follows a mixture of $\chi^2(0),\ldots,\chi^2(r)$ [Gouri\'eroux and Monfort (1995, Property 21.11)].

If $r=0$, the second term is zero. If $r=1$, the set is a half-space, and the second term is equal to $\max(U,0)^2$ with $U\sim N(0,1)$. If $r=2$, the set reduces to an angular sector in a plane. The second term is zero inside the sector. The weight $w$ is therefore equal to $\theta/(2\pi)$, where $\theta$ is the angle of the sector. The second term follows $\chi^2(1)$ if the closest point of the sector is on one of its two edges, and $\chi^2(2)$ if the closest point is the vertex. For each edge, the points of the first type form a region of angle $\pi/2$. The weight of $\chi^2(1)$ is therefore $2\times\frac{1}{4}=\frac{1}{2}$.

If $r\geq 1$, the second term is a squared distance in a space of dimension $r$, once the directions along which all the constraints remain binding are removed. In this space, the set contains a half-line starting at zero. The squared distance to this half-line is the sum of $\max(U,0)^2$, with $U\sim N(0,1)$, and of an independent variable with distribution $\chi^2(r-1)$. The second term is at most equal to this sum. Adding the first term gives the dominating mixture $\frac{1}{2}\chi^2(e+r-1)+\frac{1}{2}\chi^2(e+r)$.
\end{proof}

To compute $\mathcal{C}$, we use coordinates based on the roots of the p.g.f. $P$ of $p$. Let $x$ be a root of $P$ with multiplicity $m$. For $p(\varepsilon)$ sufficiently close to $p$, the p.g.f. of $p(\varepsilon)$ has exactly $m$ roots close to $x$. We denote them by $x_i(\varepsilon)=x+u_i(\varepsilon)$, $i=1,\ldots,m$, where $u_i(0)=0$. For $u=(u_1,\ldots,u_m)$, we write
$$
\prod_{i=1}^m(z-x-u_i)
=(z-x)^m+a_{x,1}(u)(z-x)^{m-1}+\cdots+a_{x,m}(u).
$$
The coefficients $a_{x,k}(u)$ are those of the factor associated with $x$, whereas the $a_i=p_i/p_n$ in \eqref{pgfdef} are those of the standardized polynomial $P/p_n$. The reference distribution corresponds to $u=0$, and $a_{x,k}(0)=0$ for every $k$. Up to its sign, $a_{x,k}(u)$ is the sum of the products of $k$ distinct $u_i$'s. In particular, for every $u$:
\begin{equation}
\label{rootcoordinates}
a_{x,1}(u)=-\sum_{i=1}^m u_i,\qquad
2a_{x,2}(u)=a_{x,1}(u)^2-\sum_{i=1}^m u_i^2\quad(m\geq 2).
\end{equation}
For a given $x$, we write $a_k(\varepsilon)=a_{x,k}(u(\varepsilon))$. The coefficients associated with all the distinct roots of $P$ are smooth coordinates for the distributions close to $p$. They can vary freely, except that real roots have real coefficients and conjugate roots have conjugate coefficients. Along the sequence defining a tangent direction $\tau$, smoothness ensures that the following limits exist for each distinct root $x$:
$$
\alpha_k=\lim_{\nu\rightarrow\infty}
\frac{a_k(\varepsilon_\nu)}{\varepsilon_\nu},
\qquad k=1,\ldots,m.
$$
Since the change of coordinates is smooth with a smooth inverse, its differential at $p$ gives a linear one-to-one correspondence between $\tau$ and the $\alpha_k$'s associated with all the distinct roots. The set $\mathcal{C}$ can therefore be described by constraints on the $\alpha_k$'s, with the same numbers $e$ and $r$ of independent equalities and inequalities. Conversely, if the $a_k(\varepsilon)$ have right derivatives $\alpha_k$ at $\varepsilon=0$, the path $p(\varepsilon)$ obtained by multiplying the factors and normalizing the product at $z=1$ has right derivative $\tau$.

In both families, the constraints concern the roots close to each $x$ separately. We can therefore count the equalities and the inequalities on the $\alpha_k$'s for each $x$, counting each conjugate pair only once, and add them up to get $e$ and $r$.
}

{
\subsection{Proof of Proposition \ref{prop:lr-pd}}
\label{oa:lr-pd}
\begin{proof}
In this section, $\mathcal{F}$ is the pair-decomposable family. A root with a negative real part keeps a negative real part after a small change of $p$, and imposes no constraint. Only the purely imaginary roots matter. Let $x=\mathrm{i}\,\omega$, $\omega>0$, be such a root, with multiplicity $m$. The constraints are $\mathrm{Re}\,u_i(\varepsilon)\leq 0$, $i=1,\ldots,m$. The conjugate root gives the same constraints.

If $m=1$, $a_1(\varepsilon)=-u_1(\varepsilon)$ and the constraint is $\mathrm{Re}\,a_1(\varepsilon)\geq 0$. The tangent directions associated with this pair are characterized by $\mathrm{Re}\,\alpha_1\geq 0$. The pair contributes no equality and one inequality.

If $m\geq 2$, we show that the tangent directions associated with this pair are characterized by
\begin{equation}
\label{conepd}
\mathrm{Re}\,\alpha_1\geq 0,\quad
\mathrm{Re}\,\alpha_2\geq 0,\quad
\mathrm{Im}\,\alpha_2=0,\quad
\alpha_k=0\quad(3\leq k\leq m).
\end{equation}
These conditions are necessary. Indeed, along a sequence defining a tangent direction, we have
$$
a_k(\varepsilon)=\varepsilon\alpha_k+o(\varepsilon),
\qquad k=1,\ldots,m,
$$
where we write $\varepsilon$ for $\varepsilon_\nu$. The numbers $\mathrm{Re}\,u_i(\varepsilon)$ are nonpositive and their sum is $-\mathrm{Re}\,a_1(\varepsilon)$, so that each of them is at most of order $\varepsilon$. By the real part of the second equation in \eqref{rootcoordinates}, $\sum_i(\mathrm{Im}\,u_i(\varepsilon))^2$ is also at most of order $\varepsilon$. Each $u_i(\varepsilon)$ is therefore at most of order $\varepsilon^{1/2}$, and $a_k(\varepsilon)$ is at most of order $\varepsilon^{3/2}$ for $k\geq 3$. The second equation in \eqref{rootcoordinates} also shows that $\mathrm{Im}\,a_2(\varepsilon)$ is at most of order $\varepsilon^{3/2}$, and that $\mathrm{Re}\,a_2(\varepsilon)\geq -C\varepsilon^2$ for some constant $C$. Dividing by $\varepsilon$ and letting $\varepsilon$ tend to zero gives \eqref{conepd}.

The conditions are also sufficient. Let $\alpha_1$ be a complex number with $\mathrm{Re}\,\alpha_1\geq 0$, and let $\alpha_2\geq 0$. Choose real numbers $v_1,\ldots,v_m$ such that $\sum_i v_i=0$ and $\sum_i v_i^2=2\alpha_2$. The path
$$
u_i(\varepsilon)
=-\varepsilon\alpha_1/m+\mathrm{i}\,\varepsilon^{1/2}v_i
$$
satisfies the constraints. By \eqref{rootcoordinates}, $a_1(\varepsilon)=\varepsilon\alpha_1$ and $a_2(\varepsilon)=\varepsilon\alpha_2+O(\varepsilon^2)$. Moreover, $a_k(\varepsilon)=O(\varepsilon^{3/2})$ for $k\geq 3$. The right derivative of the path of coefficients $(a_1(\varepsilon),\ldots,a_m(\varepsilon))$ at $\varepsilon=0$ is $(\alpha_1,\alpha_2,0,\ldots,0)$.

The conditions \eqref{conepd} consist of two inequalities and $2m-3$ equalities, since each complex equality $\alpha_k=0$ counts for two real equalities.

We can now apply Lemma \ref{lm:cone}. Let $s$ denote the number of distinct purely imaginary pairs, and $m_1,\ldots,m_s$ their multiplicities, with $m_1+\cdots+m_s\leq K$.
\begin{enumerate}[$i)$]
\item If there is no purely imaginary root, $e=r=0$ and the limit is zero.
\item If $s=1$ and $m_1=1$, $e=0$ and $r=1$. The limit is $\frac{1}{2}\chi^2(0)+\frac{1}{2}\chi^2(1)$.
\item For $n=3$ and $n=4$, $K=1$ and the result follows from $i)$ and $ii)$. Let $n\geq 5$, so that $K\geq 2$. A pair with multiplicity $m_j$ contributes $2m_j-1$ constraints, and $e+r=2(m_1+\cdots+m_s)-s$.

If $s=1$ and $m_1=K$, $e=2K-3$ and $r=2$. By Lemma \ref{lm:cone}, the limit is
$$
w\chi^2(2K-3)+\tfrac{1}{2}\chi^2(2K-2)+(\tfrac{1}{2}-w)\chi^2(2K-1),\qquad 0\leq w\leq \tfrac{1}{2}.
$$
In all the other cases with $s\geq 1$, $e+r\leq 2K-2$. By Lemma \ref{lm:cone}, the limit is stochastically dominated by $\frac{1}{2}\chi^2(2K-3)+\frac{1}{2}\chi^2(2K-2)$, and therefore by the mixture above for any $w\in[0,1/2]$. This mixture is stochastically decreasing in $w$. For even $n$, taking $w=0$ gives the bound. For odd $n$, it remains to show that $w=1/4$ when $s=1$ and $m_1=K$.

Let $n=2K+1$. Then $P=RQ^K$, where $Q(z)=1-q+qz^2$ and $R(z)=1-b+bz$, with $0<q<1$ and $0<b<1$. We identify a direction $\tau$ with the polynomial $\sum_j\tau_jz^j$. The inner product defined by the Fisher information matrix is $\langle\tau,\tau^*\rangle=\sum_{j=0}^n\tau_j\tau^*_j/p_j$. The directions along which all the constraints in \eqref{conepd} remain binding form a space of dimension $n-(2K-1)=2$. They are obtained by varying $b$ and $q$, and are spanned by
$$
\tau^{(1)}=(z-1)Q^K,\qquad \tau^{(2)}=(z^2-1)RQ^{K-1}.
$$
The two edges of the sector are generated, up to these directions, by
$$
\tau^{(3)}=(z-Q)RQ^{K-1},\qquad \tau^{(4)}=-(z^2-1)^2RQ^{K-2}.
$$
Indeed, $\tau^{(3)}$ is the right derivative at $\varepsilon=0$ of the path obtained by replacing one factor $Q$ by $(1-\varepsilon)Q+\varepsilon z$. Only one pair of roots moves, and its real part is $-\varepsilon/[2q(1-\varepsilon)]$, so that $\mathrm{Re}\,\alpha_1>0$ and $\alpha_2=0$. Similarly, $\tau^{(4)}$ is obtained by replacing $q$ by $q+\varepsilon^{1/2}$ in one factor $Q$ and by $q-\varepsilon^{1/2}$ in another one. The product of these two factors is $Q^2-\varepsilon(z^2-1)^2$. Its roots are purely imaginary and distinct, so that $\mathrm{Re}\,\alpha_1=0$ and $\alpha_2>0$.

We now show that $\tau^{(4)}$ is orthogonal to $\tau^{(1)}$, $\tau^{(2)}$ and $\tau^{(3)}$. Let $c_j$, $j=0,\ldots,K$, denote the probabilities of $\mathcal{B}(K,q)$. Then $p_{2j}=(1-b)c_j$ and $p_{2j+1}=bc_j$. The coefficients of $z^{2j}$ in $Q^K$, $Q^{K-1}$ and $z^2Q^{K-1}$ are $c_j$, $c_j(K-j)/[K(1-q)]$ and $c_jj/(Kq)$, respectively. For $i=1,2,3$, the ratios $\tau^{(i)}_{2j}/p_{2j}$ and $\tau^{(i)}_{2j+1}/p_{2j+1}$ are therefore affine functions of $j$. Moreover, the sequences $\tau^{(4)}_{2j}$ and $\tau^{(4)}_{2j+1}$, $j=0,\ldots,K$, are proportional to the coefficients of the polynomial $(y-1)^2(1-q+qy)^{K-2}$ in $y$. This polynomial and its derivative are equal to zero at $y=1$, so that
$$
\sum_{j=0}^K\tau^{(4)}_{2j}=\sum_{j=0}^Kj\,\tau^{(4)}_{2j}=0,\qquad
\sum_{j=0}^K\tau^{(4)}_{2j+1}=\sum_{j=0}^Kj\,\tau^{(4)}_{2j+1}=0.
$$
It follows that $\langle\tau^{(4)},\tau^{(i)}\rangle=0$ for $i=1,2,3$. The two edges of the sector are therefore orthogonal, $\theta=\pi/2$ and $w=1/4$.\qedhere
\end{enumerate}
\end{proof}
}

{
\subsection{Proof of Proposition \ref{prop:lr-pb}}
\label{oa:lr-pb}
\begin{proof}
In this section, $\mathcal{F}$ is the Poisson-binomial family. All the roots of $P$ are real and must remain real. Let $x$ be a root with multiplicity $m$. The numbers $u_i(\varepsilon)$, $a_k(\varepsilon)$ and $\alpha_k$ are real.

If $m=1$, the root remains real after a small change of $p$, and imposes no constraint.

If $m\geq 2$, we show that the tangent directions associated with this root are characterized by
\begin{equation}
\label{conepb}
\alpha_2\leq 0,\quad \alpha_k=0\quad(3\leq k\leq m).
\end{equation}
These conditions are necessary. Indeed, along a sequence defining a tangent direction, we have $a_k(\varepsilon)=\varepsilon\alpha_k+o(\varepsilon)$, $k=1,\ldots,m$. By \eqref{rootcoordinates}, $\sum_i u_i(\varepsilon)^2$ is at most of order $\varepsilon$. Each $u_i(\varepsilon)$ is therefore at most of order $\varepsilon^{1/2}$, and $a_k(\varepsilon)$ is at most of order $\varepsilon^{3/2}$ for $k\geq 3$. Moreover, $2a_2(\varepsilon)\leq a_1(\varepsilon)^2$, which is at most of order $\varepsilon^2$. Dividing by $\varepsilon$ and letting $\varepsilon$ tend to zero gives \eqref{conepb}.

The conditions are also sufficient. Let $\alpha_1$ be a real number and let $\alpha_2\leq 0$. Choose real numbers $v_1,\ldots,v_m$ such that $\sum_i v_i=0$ and $\sum_i v_i^2=-2\alpha_2$. The path
$$
u_i(\varepsilon)
=-\varepsilon\alpha_1/m+\varepsilon^{1/2}v_i
$$
gives $a_1(\varepsilon)=\varepsilon\alpha_1$, $a_2(\varepsilon)=\varepsilon\alpha_2+O(\varepsilon^2)$ and $a_k(\varepsilon)=O(\varepsilon^{3/2})$ for $k\geq 3$. The right derivative of the path of coefficients $(a_1(\varepsilon),\ldots,a_m(\varepsilon))$ at $\varepsilon=0$ is $(\alpha_1,\alpha_2,0,\ldots,0)$.

The conditions \eqref{conepb} consist of one inequality and $m-2$ equalities.

We can now apply Lemma \ref{lm:cone}. Let $d$ denote the number of distinct roots, and $m_1,\ldots,m_d$ their multiplicities, with $m_1+\cdots+m_d=n$.
\begin{enumerate}[$i)$]
\item If the roots are distinct, $e=r=0$ and the limit is zero.
\item If $Y\sim\mathcal{B}(n,q)$, $P$ has a single root with multiplicity $n$. Then $e=n-2$ and $r=1$, and the limit is $\frac{1}{2}\chi^2(n-2)+\frac{1}{2}\chi^2(n-1)$.
\item If $Y$ is not binomial, $d\geq 2$ and $e+r=\sum_{j=1}^d(m_j-1)=n-d$. If $d=n$, the limit is zero by $i)$. If $d<n$, $r\geq 1$ and, by Lemma \ref{lm:cone}, the limit is stochastically dominated by $\frac{1}{2}\chi^2(n-d-1)+\frac{1}{2}\chi^2(n-d)$. This mixture is stochastically decreasing in $d$, and $d\geq 2$.\qedhere
\end{enumerate}
\end{proof}
}

{
\subsection{Limit distribution of the $t$-ratio of $\hat\Delta_{3,T}$}
\label{oa:tratio}
We show that the $t$-ratio of $\hat\Delta_{3,T}$ in Section \ref{sec:tests-pb} converges in distribution to $-|U|/2$ when $Y\sim\mathcal{B}(3,q)$.
\begin{proof}
A translation of $z$ that cancels the coefficient of $z^2$ transforms $P(z)/p_3$ into a polynomial $z^3+bz+c$, where $b$ and $c$ are smooth functions of $p$. The discriminant is then:
$$
\Delta_3=-p_3^4(4b^3+27c^2).
$$
At the binomial distribution, $P$ has a triple root and $b=c=0$. The estimators $\hat b_T$ and $\hat c_T$ are therefore of order $T^{-1/2}$. The term in $\hat b_T^3$ is negligible with respect to the term in $\hat c_T^2$, and $\hat\Delta_{3,T}$ is equivalent to $-27p_3^4\hat c_T^2$. Similarly, the gradient of $\Delta_3$ at $\hat p_T$ is equivalent to $-54p_3^4\hat c_T$ times the gradient of $c$, which is nonzero on the simplex. Let $\sigma_c^2$ denote the asymptotic variance of $\sqrt{T}\hat c_T$. The estimated standard error of $\sqrt{T}\hat\Delta_{3,T}$ is equivalent to $54p_3^4|\hat c_T|\sigma_c$. The $t$-ratio is therefore equivalent to:
$$
-\frac{27p_3^4\sqrt{T}\hat c_T^2}{54p_3^4|\hat c_T|\sigma_c}=-\frac{1}{2}\,\frac{\sqrt{T}|\hat c_T|}{\sigma_c}.
$$
Since $\sqrt{T}\hat c_T/\sigma_c$ converges in distribution to $N(0,1)$, the $t$-ratio converges in distribution to $-|U|/2$.
\end{proof}
}

\begin{thebibliography}{99}

\bibitem{adm2018} {Adm, M., Garloff, J., and M., Tyaglov (2018): ``Total Nonnegativity of Finite Hurwitz Matrices and Root Location of Polynomials'', Journal of Mathematical Analysis and Applications, 467, 148--170.}

\bibitem{aissen1952} {Aissen, M., Schoenberg, I., and A., Whitney (1952): ``On the Generating Functions of Totally Positive Sequences I'', Journal d'Analyse Math\'ematique, 2, 93--103.}

\bibitem{arai2021grassmann} {Arai, T. (2021): ``Multivariate Binary Probability Distribution in the Grassmann Formalism'', Physical Review E, 103, 062104.}

\bibitem{asner1970} {Asner, B. (1970): ``On the Total Nonnegativity of the Hurwitz Matrix'', SIAM Journal on Applied Mathematics, 18, 407--414.}

\bibitem{borcea2009} {Borcea, J., Br\"and\'en, P., and T., Liggett (2009): ``Negative Dependence and the Geometry of Polynomials'', Journal of the American Mathematical Society, 22, 521--567.}

\bibitem{briggs1985a} {Briggs, W. (1985a): ``The Relationship between Zeros and Factors of Binding Polynomials and Cooperativity in Protein-Ligand Binding'', Journal of Theoretical Biology, 114, 605--614.}

\bibitem{briggs1985b} {Briggs, W. (1985b): ``Zeros and Factors of Polynomials with Positive Coefficients and Protein-Ligand Binding'', Rocky Mountain Journal of Mathematics, 15, 75--89.}

\bibitem{brunel2018} {Brunel, V.-E. (2018): ``Learning Signed Determinantal Point Processes through the Principal Minor Assignment Problem'', Advances in Neural Information Processing Systems, 31, 7365--7374.}

\bibitem{comon1994} {Comon, P. (1994): ``Independent Component Analysis, A New Concept?'', Signal Processing, 36, 287--314.}

\bibitem{drton2009} {Drton, M. (2009): ``Likelihood Ratio Tests and Singularities'', Annals of Statistics, 37, 979--1012.}

\bibitem{gantmacher1959} {Gantmacher, F. (1959): ``The Theory of Matrices'', Vol. 2, Chelsea, New York.}

\bibitem{gartrell2019} {Gartrell, M., Brunel, V.-E., Dohmatob, E., and S., Krichene (2019): ``Learning Nonsymmetric Determinantal Point Processes'', Advances in Neural Information Processing Systems, 32, 6718--6728.}

\bibitem{gelfand2008} {Gelfand, I., Kapranov, M., and A., Zelevinsky (2008): ``Discriminants, Resultants and Multidimensional Determinants'', Springer (first edition 1994).}

\bibitem{gourierouxhollymonfort1982} {Gouri\'eroux, C., Holly, A., and A., Monfort (1982): ``Likelihood Ratio Test, Wald Test, and Kuhn-Tucker Test in Linear Models with Inequality Constraints on the Regression Parameters'', Econometrica, 50, 63--80.}

\bibitem{gourierouxlu2024} {Gouri\'eroux, C., and Y., Lu (2024): ``Corrigendum and Comments to Tang and Tang (2023), `The Poisson Binomial Distribution---Old \& New', Statistical Science'', preprint.}

\bibitem{gourierouxlu2026} {Gouri\'eroux, C., and Y., Lu (2026): ``Identification and Estimation of Nonsymmetric Determinantal Point Processes'', arXiv:2610.14520.}

\bibitem{gourieroux2026finite} {Gouri\'eroux, C., Lu, Y., and A., Monfort (2026): ``Finite Random Sets: Stochastic Dominance, Determinantal Point Process, and Basket Derivatives'', Working Paper.}

\bibitem{gourieroux2025dynamic} {Gouri\'eroux, C., and N., Meddahi (2025): ``Dynamic Log-Linear Probability Model with Interactions'', in Seven Decades of Econometrics and Beyond, B. Baltagi and L. M\'aty\'as (eds.), Springer, 453--473.}

\bibitem{gourierouxmonfort1995} {Gouri\'eroux, C., and A., Monfort (1995): ``Statistics and Econometric Models'', Vol. 2, Cambridge University Press.}

\bibitem{gourierouxmonfortrenne2017} {Gouri\'eroux, C., Monfort, A., and J.-P., Renne (2017): ``Statistical Inference for Independent Component Analysis: Application to Structural VAR Models'', Journal of Econometrics, 196, 111--126.}

\bibitem{hardy1952} {Hardy, G., Littlewood, J., and G., P\'olya (1952): ``Inequalities'', 2nd edition, Cambridge University Press.}

\bibitem{hartfielloewy1984} {Hartfiel, D., and R., Loewy (1984): ``On Matrices Having Equal Corresponding Principal Minors'', Linear Algebra and its Applications, 58, 147--167.}

\bibitem{hermite1856} {Hermite, C. (1856): ``Extrait d'une lettre de M. Ch. Hermite \`a M. Borchardt sur le nombre des racines d'une \'equation alg\'ebrique comprises entre des limites donn\'ees'', Journal f\"ur die Reine und Angewandte Mathematik, 52, 39--51.}

\bibitem{hough2006} {Hough, J., Krishnapur, M., Peres, Y., and B., Vir\'ag (2006): ``Determinantal Processes and Independence'', Probability Surveys, 3, 206--229.}

\bibitem{hurwitz1895} {Hurwitz, A. (1895): ``Ueber die Bedingungen, unter welchen eine Gleichung nur Wurzeln mit negativen reellen Theilen besitzt'', Mathematische Annalen, 46, 273--284.}

\bibitem{janson2010} {Janson, S. (2010): ``Resultant and Discriminant of Polynomials'', DP Uppsala University.}

\bibitem{johnson2020} {Johnson, C., Smith, R., and M., Tsatsomeros (2020): ``Matrix Positivity'', Cambridge Tracts in Mathematics, Vol. 221, Cambridge University Press.}

\bibitem{kamizawa2024} {Kamizawa, T., Jamio\l kowski, A., Matsuoka, T., and N., Watanabe (2024): ``On the p-Irreducibility of Quintic Positive Polynomials'', IMA Journal of Applied Mathematics, 89, 598--621.}

\bibitem{kellogg1972} {Kellogg, R. (1972): ``On Complex Eigenvalues of M and P Matrices'', Numerische Mathematik, 19, 170--175.}

\bibitem{klich2026} {Klich, I. (2026): ``On Factorizing Aggregate Counting Distributions into Independent Latent Processes'', arXiv:2607.14409.}

\bibitem{kuleszataskar2012} {Kulesza, A., and B., Taskar (2012): ``Determinantal Point Processes for Machine Learning'', Foundations and Trends in Machine Learning, 5, 123--286.}

\bibitem{lebowitz2016central} {Lebowitz, J., Pittel, B., Ruelle, D., and E., Speer (2016): ``Central Limit Theorems, Lee--Yang Zeros, and Graph-Counting Polynomials'', Journal of Combinatorial Theory, Series A, 141, 147--183.}

\bibitem{leonetti2018} {Leonetti, P. (2018): ``Finite Partially Exchangeable Laws Are Signed Mixtures of Product Laws'', Sankhya A, 80, 195--214.}

\bibitem{lienardchipart1914} {Li\'enard, A., and M., Chipart (1914): ``Sur le signe de la partie r\'eelle des racines d'une \'equation alg\'ebrique'', Journal de Math\'ematiques Pures et Appliqu\'ees, 10, 291--346.}

\bibitem{lukacs1972} {Lukacs, E. (1972): ``A Survey of the Theory of Characteristic Functions'', Advances in Applied Probability, 4, 1--38.}

\bibitem{mckenzie1985} {McKenzie, E. (1985): ``Some Simple Models for Discrete Variate Time Series'', Water Resources Bulletin, 21, 645--650.}

\bibitem{poinas2026} {Poinas, A. (2026): ``On Determinantal Point Processes with Nonsymmetric Kernels'', Electronic Journal of Probability, 31, paper no. 94.}

\bibitem{rising2013} {Rising, J. (2013): ``Advances in the Theory of Determinantal Point Processes'', PhD thesis, University of Pennsylvania.}

\bibitem{tang2023} {Tang, W., and F., Tang (2023): ``The Poisson Binomial Distribution---Old \& New'', Statistical Science, 38, 108--119.}

\bibitem{urschel2017} {Urschel, J., Brunel, V.-E., Moitra, A., and P., Rigollet (2017): ``Learning Determinantal Point Processes with Moments and Cycles'', Proceedings of the 34th International Conference on Machine Learning, PMLR 70, 3511--3520.}

\bibitem{zhiliu1999} {Zhi, L., and Z., Liu (1999): ``P-Irreducibility of Binding Polynomials'', Computers \& Mathematics with Applications, 38, 1--10.}

\end{thebibliography}
\end{document}